\pdfoutput=1
\documentclass[aps, prd, 10pt, twocolumn, preprintnumbers, floatfix]{revtex4-2}

\usepackage[colorlinks=true,breaklinks=true]{hyperref}
\usepackage[dvipsnames]{xcolor}
\definecolor{linkblue}{HTML}{1F4E9C}
\definecolor{markviolet}{HTML}{6250D6}
\hypersetup{linkcolor=linkblue,citecolor=linkblue,urlcolor=markviolet,pdftitle={Fast Flavor Conversion: Pendulum Breakup, Depolarization Window, and End State},pdfauthor={Basudeb Dasgupta}}
\usepackage{mathtools}
\usepackage{amsmath}
\usepackage{amsfonts}
\usepackage{amssymb}
\usepackage{booktabs}
\usepackage{fontawesome5}
\usepackage{orcidlink}
\usepackage{microtype}

\allowdisplaybreaks

\bibpunct{[}{]}{,}{n}{}{,}

\usepackage{graphicx}
\graphicspath{{./figs/}}

\newcommand{\dd}{\mathrm{d}}
\newcommand{\ii}{\mathrm{i}}
\newcommand{\vP}{\mathbf{P}}
\newcommand{\vH}{\mathbf{H}}
\newcommand{\ethree}{\hat{\mathbf e}_3}
\newcommand{\band}{\mathcal{B}}
\newcommand{\NB}{N_{\band}}
\newcommand{\Ku}{\mathcal K}

\renewcommand{\Im}{\operatorname{Im}}
\renewcommand{\Re}{\operatorname{Re}}

\begin{document}

\title{Fast Flavor Conversion: Pendulum Breakup, Depolarization Window, and End State}

\author{Basudeb Dasgupta \orcidlink{0000-0001-6714-0014}} 
\affiliation{Tata Institute of Fundamental Research, Homi Bhabha Road, Mumbai, 400005, India}

\begin{abstract}
Simulations of dense neutrino gases with an angular crossing show either a flavor pendulum or a steady depolarized end state. We relate the two within one picture, in which each neutrino is a spin driven by the unstable modes of the transverse flavor field. The pendulum breaks, as we show for two beams, because it waits near its unstable state for most of each period while every other band mode grows at its linear rate. At each swing a sideband retains a seed-independent fraction of its gain, which we obtain exactly for a small seed, since the two-beam equations are integrable. Two beams appear only to dephase, and we believe that they cannot strictly depolarize. At second order in the waves, Fermi's golden rule for driven spins gives the quasi-linear relaxation rate of the lepton number at each velocity, for any phases of the waves. A velocity continuum can depolarize subject to a window criterion, set by the overlap of the box modes and the spread of resonant velocities, that we estimate for a weak instability. In simulations followed to $t\gamma_{\max}=150$, relaxation generally needs several band modes, and well within the window criterion every simulation of a weak instability at a shallow crossing relaxes on time average. For a weak instability at a shallow crossing the end state follows in closed form from the initial distribution. It agrees with the relaxed simulations to a few percent, and to about 5--10\% for deep crossings or strong instabilities, which lie beyond its assumptions.
\end{abstract}

\date{12 December 2026}
\maketitle

\tableofcontents

\section{Introduction}

Neutrinos in a collapsing star or a neutron-star merger are dense enough to appreciably forward-scatter off one another, and the resulting refraction couples their flavor evolution~\cite{Pantaleone:1992eq,Samuel:1993uw}; for reviews, see Refs.~\cite{Duan:2010bg,Richers:2022zug,Volpe:2023met,Johns:2025mlm,Fiorillo:2026gzy}. We describe the neutrinos by their lepton-number distribution, i.e., electron-flavor minus heavy-flavor lepton number as a function of direction, with antineutrinos counted negatively. If this distribution changes sign at some direction, an angular crossing or simply a crossing, the flavor evolution becomes unstable on the scale~$\mu^{-1}=(\sqrt2G_Fn_\nu)^{-1}$, set by the neutrino density and independent of the neutrino masses~\cite{Sawyer:2005jk,Sawyer:2015dsa,Chakraborty:2016lct,Dasgupta:2016dbv,Izaguirre:2016gsx,Capozzi:2017gqd,Dasgupta:2025quc,Dasgupta:2018ulw,Morinaga:2021vmc,Dasgupta:2021gfs}. This scale is typically a centimeter or less, far below what hydrodynamic simulations resolve. So what matters for supernova and merger physics~\cite{Dasgupta:2011jf,Glas:2019ijo,Li:2021vqj,Ehring:2023abs,Xiong:2024pue,Wang:2025nii} is the end state of the~instability.

Two pictures of this end state have coexisted. In the first, the instability saturates into a flavor pendulum, in which the flavor content periodically leaves its initial state in a large swing and returns to it. The pendulum is the simplest nonlinear solution. For fast conversions it was first found analytically for four beams, by us with Sen~\cite{Dasgupta:2017oko}, and then as an inverted pendulum by Johns et al.~\cite{Johns:2019izj} and Padilla-Gay et al.~\cite{Padilla-Gay:2021haz}. Its slow analog had been solved exactly earlier~\cite{Samuel:1995ri} and recognized as a pendulum~\cite{Hannestad:2006nj,Duan:2007mv}. The pendulum is generic whenever a symmetry reduces the phase space to a few degrees of freedom~\cite{Fiorillo:2026lyz}.

In the second picture, which we proposed with Bhattacharyya~\cite{Bhattacharyya:2020dhu,Bhattacharyya:2020jpj}, hereafter B20a and B20b, the gas settles into a quasi-steady end state. The coarse-grained flavor is then fully mixed on the side with less lepton number, the ``minority'' side, and partly mixed on the other, the ``majority'' side, by an amount that lepton-number conservation fixes. We called this irreversible mixing ``depolarization'', by analogy with the relaxation of coarse-grained parcels of spins in a magnet. Earlier, slow collective oscillations had been seen to decohere~\cite{Raffelt:2007yz,Mangano:2014zda,Mirizzi:2015fva}. In a stationary two-beam model of slow oscillations, the minority antineutrinos ended almost depolarized and the neutrinos converted by the amount that lepton-number conservation fixes~\cite{Martin:2019kgi}. For fast conversions, a one-dimensional simulation with many velocities had found flavor waves that remain coherent~\cite{Martin:2019gxb}. B20a found instead that its simulations relax, and a later paper of ours, hereafter B22, found that the distributions of Ref.~\cite{Martin:2019gxb} also relax at later times~\cite{Bhattacharyya:2022eed}. The relaxation proceeds by a cascade of power to small angular scales~\cite{Bhattacharyya:2020jpj,Johns:2020qsk}.

Several groups have since found this end state in simulations~\cite{Wu:2021uvt,Richers:2021nbx,Richers:2021xtf,Richers:2022bkd} and in a global simulation~\cite{Nagakura:2022kic}. A simulation, as we use the word, solves the flavor equations on a periodic interval of length~$L$, the box, starting from a uniform state with a small random perturbation. With other boundary conditions the side that ends fully depolarized can change~\cite{Zaizen:2023ihz}. The end state has been turned into prescriptions~\cite{Bhattacharyya:2022eed,Zaizen:2022cik,Xiong:2023vcm,Richers:2024zit,Goimil-Garcia:2025ozm}, with analogs for slow conversion~\cite{Chen:2026oym} and for the collisional instability~\cite{Froustey:2025nbi,Liu:2026bmw}, and these prescriptions are used in supernova and merger models~\cite{Xiong:2024pue,Wang:2025nii}.

The methods of plasma physics were brought to fast conversions early. Chakraborty et al.~\cite{Chakraborty:2016lct} formulated fast modes as waves in space and time, and we, with Mirizzi and Sen~\cite{Dasgupta:2016dbv}, separated their growth in time from their growth in space. Matter suppresses the latter, as it suppresses slow collective oscillations~\cite{Esteban-Pretel:2008ovd,Chakraborty:2011nf}, but not the former~\cite{Dasgupta:2015iia,Capozzi:2016oyk}. This explained why fast instabilities appeared in time~\cite{Sawyer:2015dsa} but were suppressed in space~\cite{Chakraborty:2016lct}. Izaguirre et al.~\cite{Izaguirre:2016gsx} wrote the dispersion relation between frequency and wavenumber. Capozzi et al.~\cite{Capozzi:2017gqd} showed, however, that a complex wavenumber at real frequency does not by itself mean an instability and classified instabilities as absolute or convective. The dispersion relation was then studied for continuous distributions with shallow to deep crossings~\cite{Yi:2019hrp}. Exact single-wave solutions were found by Duan et al.~\cite{Duan:2021woc} and later in Refs.~\cite{Fiorillo:2023hlk,Liu:2025muc}. Fiorillo and Raffelt have since developed a theory of the flavor plasma, including a quasi-linear theory~\cite{Fiorillo:2024qbl} with which they computed the end state of simulations~\cite{Fiorillo:2026byh}. Quasi-linear theory is the plasma description of a distribution slowly reshaped by many weak waves~\cite{Vedenov:1961,Drummond:1962}. Johns described the end state as a mixing equilibrium of maximum entropy~\cite{Johns:2023jjt}, and flavor-wave transport on such a background was developed in Ref.~\cite{Johns:2025yxa}.

Liu et al.\ reconciled the two pictures numerically~\cite{Liu:2025muc}. They found that a two-beam simulation shows the pendulum when its box holds one unstable mode and relaxes in some other cases. However, why such simulations relax has not been derived. B20a observed, and B22 assumed, that the phases of the waves randomize. Why should a pendulum give way to the end state, why do some systems relax and others not, and how does the end state follow from the initial~distribution?

In this paper we address these questions within one picture, in which each neutrino is a spin and the unstable modes are the waves that drive it (Sec.~\ref{sec:picture}). We derive two steps toward the randomization of the phases. First, for two beams, the pendulum waits for a long time near its unstable state, every other unstable mode grows during this wait, and the pendulum breaks up (Sec.~\ref{sec:break}). Second, at second order in the waves, the average over neutrinos of one velocity but different starting points removes the cross terms between modes, for any phases, and gives the quasi-linear relaxation rate (Sec.~\ref{sec:golden}). Beyond second order the rate needs random phases, which we still~assume.

Whether the neutrinos then depolarize depends on the spread of their velocities. Two beams are integrable, and each beam responds as a single spin, so we expect a two-beam simulation to dephase rather than depolarize (Sec.~\ref{sec:twobeam}). A velocity continuum can depolarize when the resonances of neighboring box modes overlap but each is narrower than the spread of resonant velocities. This gives a window criterion, which we estimate and compare with simulations followed to~$t\gamma_{\max}=150$ (Sec.~\ref{sec:continuum}). Its upper limit is the condition for quasi-linear saturation rather than trapping~\cite{Vedenov:1961}, which here means a pendulum, in the form that Fiorillo and Raffelt gave for flavor waves~\cite{Fiorillo:2026att}. Our contribution is the lower limit, set by the spread of resonant velocities, and the numerical tests of both. When the instability is weak and the crossing shallow~\cite{Yi:2019hrp}, i.e., the growth rates are small and the minority side holds little lepton number, the initial distribution alone fixes the end state in closed form (Sec.~\ref{sec:profile}). A deep crossing or a strong instability goes beyond these assumptions, and there we do not expect the theory to work, at least naively (Sec.~\ref{sec:approx}). Section~\ref{sec:old} gives a perspective on earlier work. A companion Letter~\cite{Dasgupta:2026prl} presents the mechanism and the closed form in brief. This paper gives the derivations in full and tests them against a large set of simulations, both where our assumptions hold and beyond them, for deep crossings and strong instabilities, where the theory still agrees with the relaxed simulations, typically to~$5$--$10\%$.

\section{Physical Picture}\label{sec:picture}

In this section we set up the picture used throughout the paper, in which each neutrino is a spin and the unstable modes of the transverse flavor field are the waves that drive it. In the frame in which a single mode is static, the action of that mode on a spin is simple. It gives the resonance, the adiabatic tilt and the relaxation of a parcel, on which the later sections~build.

\subsection{Equations of motion and notation}\label{sec:eom}

\begin{table*}[t]
\caption{Notation.}
\label{tab:notation}
\begin{tabular*}{\textwidth}{@{}l@{\extracolsep{\fill}}l@{}}
\toprule
$\vP$ & flavor vector of lepton number (neutrinos minus antineutrinos) at velocity $v$\\
$M$, $\vP^\perp$, $\mathfrak p$ & its lepton number $\vP\cdot\ethree$, its transverse part, and the latter as a complex number\\
$G$, $G_n$ & initial lepton-number distribution and its moments $\int\dd v\,v^nG$\\
$M_n$, $\langle M\rangle$, $p$ & moments of $M$, the lepton number of a parcel, and the fraction $\lim_{t\to\infty}\langle M\rangle/G$ left\\
$\vH$ & field $\vP_0-v\vP_1$ in the lab frame, with longitudinal part $(M_0-vM_1)\ethree\simeq(G_0-vG_1)\ethree$\\
$\mathbf h$, $\mathbf h_K$, $\mathfrak h$ & transverse field, its mode $K$, and the transverse field as a complex number\\
$K$, $\Omega=\Omega_R+\ii\gamma$ & wavenumber and frequency of a mode in the lab frame\\
$k$, $\omega=\omega_R+\ii\gamma$ & the same in the shifted variables, Eq.~\eqref{eq:shifts}\\
$v_r=\omega_R/k$, $\Delta_K=\omega_R-kv$ & resonant velocity and detuning of mode $K$\\
$\tilde\vH$, $\tilde{\mathbf e}_{1,2}$ & effective field and transverse axes in the frame corotating with mode $K$\\
$I_\pm$, $v_c$ & lepton numbers on the majority and minority sides; the crossing velocity\\
$\band$, $\NB$ & band of unstable wavenumbers; number of band modes in a box of length $L$\\
$y_K$, $B_K$, $\mathcal L_K$ & power, form factor and Lorentzian kernel of mode $K$\\
$\gamma_{\max}$, $S$ & maximal growth rate; spread of resonant velocities of the modes growing faster than $\gamma_{\max}/2$\\
$\varepsilon$, $T$, $q$, $\kappa$, $\gamma_{\rm sb}$, $\lambda$ & seed, period, sideband offset, return fraction, linear and period-averaged sideband growth rates\\
\bottomrule
\end{tabular*}
\end{table*}

We use the standard setting of one dimension~$x$, axial symmetry about it, two flavors, no collisions and massless neutrinos, in units~$\mu=1$. In this fast limit the equations of motion close on the difference between neutrinos and antineutrinos~\cite{Chakraborty:2016lct}. A single density matrix of lepton number at each velocity therefore suffices, and we write it as a flavor vector~$\vP$. The velocity~$v$ is the cosine of the angle to the~$x$ axis. Initially each~$\vP$ points along~$\pm\ethree$ and has the length~$|G|$, which stays constant, where~$G$ is the lepton-number distribution. The flavor vectors~obey
\begin{equation}
(\partial_t+v\,\partial_x)\,\vP=(\vP_0-v\,\vP_1)\times\vP,
\label{eq:eom}
\end{equation}
with moments~$\vP_n=\int_{-1}^{1}\dd v\,v^n\vP$. Each flavor vector is thus a spin that advects along~$x$ at its fixed velocity~$v$ and precesses about the field~$\vH=\vP_0-v\,\vP_1$ made by all the neutrinos at that~point.

We split each vector into parts along and across~$\ethree$, $\vP=\vP^\parallel+\vP^\perp$ with~$\vP^\parallel=M\ethree$. The longitudinal component~$M\equiv\vP\cdot\ethree$ is the lepton number, interpreted as the local magnetization. Its initial value is~$G$, its moments are~$M_n=\int\dd v\,v^nM$, and its integral~$\int\dd v\,M$ is conserved. The field splits in the same way, into the longitudinal part~$(M_0-vM_1)\ethree$ and the transverse field~$\mathbf h\equiv\vH^\perp$. A precession about~$\ethree$ leaves~$M$ unchanged, so only~$\mathbf h$ can change the lepton number. The neutrinos of one velocity with different initial positions~$x_0$ in the box form a ``parcel'', and we write averages over the box at fixed velocity, i.e., over a parcel, as~$\langle\cdots\rangle$. Thus~$\langle M\rangle$ is the lepton number of a parcel, and~$p=\lim_{t\to\infty}\langle M\rangle/G$ is the fraction of~$G$ that is left at the~end.

With~$\int\dd v\,G>0$, the velocities with~$G<0$ form the minority side, those with~$G>0$ the majority side, and the velocity~$v_c$ where~$G$ changes sign is the crossing. We restrict ourselves to a single crossing and write~$I_\pm=\int_{G\gtrless0}\dd v\,|G|$ for the lepton numbers on the majority and minority~sides.

We write quantities that depend on velocity, such as~$\vP$ and~$G$, without the argument~$v$, unless a second velocity such as~$v'$ appears. Moments are denoted by the subscript~$n$, and quantities of a mode by the subscript~$K$. Flavor vectors are bold, and their components and magnitudes are not. A transverse vector is also written as the complex number~$a^1+\ii a^2$, in fraktur ($\mathfrak p$ for~$\vP^\perp$, $\mathfrak h$ for~$\mathbf h$). Calligraphic letters denote the band~$\band$, the principal value~$\mathcal P$, the Lorentzian kernel~$\mathcal L_K$ and the Kubo number~$\mathcal K$. Table~\ref{tab:notation} collects the main~symbols.

\begin{figure}[b]
\includegraphics[width=\columnwidth]{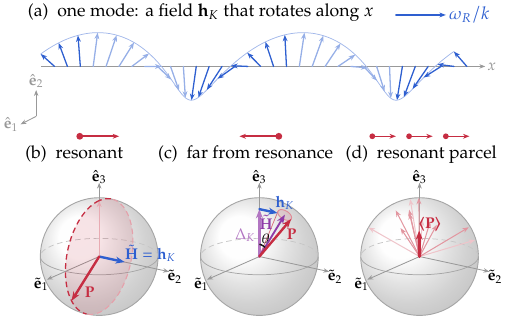}
\caption{Spins driven by waves, in flavor space, with~$\ethree$ along lepton number. (a) One mode~$\mathbf h_K$, shown in the shifted variables as~$e^{\ii(kx-\omega t)}$, with its phase velocity~$\omega_R/k$ (blue arrow); the arrows below show the velocities of the neutrinos in the next three panels, drawn in the corotating frame, where~$\mathbf h_K$ is static; (b) a resonant~$\vP$ precesses in the shaded plane perpendicular to~$\mathbf h_K$; (c) far from resonance~$\vP$ precesses on a narrow cone about~$\tilde{\mathbf H}$, tilted by~$\theta$; (d) the spins of a resonant parcel (one velocity, many initial positions~$x_0$), driven by the overlapping modes of a velocity continuum; their average~$\langle\vP\rangle$ shrinks along~$\ethree$.}
\label{fig:spins}
\end{figure}

\subsection{Box modes and the band}\label{sec:band}

The transverse field is what drives the spins, and at all times it is a sum of modes, $\mathbf h=\sum_K\mathbf h_K$. In linear theory~$\mathbf h_K\propto e^{\ii(Kx-\Omega t)}$, i.e., a wave in space and time~\cite{Chakraborty:2016lct}, with~$\Omega=\Omega_R+\ii\gamma$ set by the initial distribution and independent of~$x$ and~$t$. In the shifted variables~$k=K+G_1$ and~$\omega=\Omega+G_0$ of Sec.~\ref{sec:frames}, a small transverse perturbation~$\mathfrak p$~obeys
\begin{equation}
(\omega-vk)\,\mathfrak p=G\,(\mathfrak p_0-v\mathfrak p_1).
\label{eq:disp}
\end{equation}
Growing modes, with~$\gamma(K)=\Im\Omega>0$, exist if and only if~$G$ has a crossing~\cite{Morinaga:2021vmc,Dasgupta:2021gfs,Dasgupta:2025quc}. This is the analog of Penrose's criterion for plasmas~\cite{Penrose:1960}. The connection was noted in Ref.~\cite{Fiorillo:2023hlk}, and Ref.~\cite{Dasgupta:2025quc} derived the analogs of Penrose's conditions for fast, slow and mixed instabilities. For a single crossing the growing modes form the ``band''~$\band$, of total length~$|\band|$ and maximal growth rate~$\gamma_{\max}$. A periodic box of length~$L$ admits only the wavenumbers~$K=2\pi n/L$, and it therefore~holds
\begin{equation}
\NB=\frac{L\,|\band|}{2\pi}
\label{eq:NB}
\end{equation}
band modes, as Liu et al.\ noted~\cite{Liu:2025muc}.

Each mode is resonant with the neutrinos that move at its phase velocity~$v_r=\omega_R/k$, with~$\omega_R=\Re\omega$~\cite{Fiorillo:2024bzm}, over a width~$\gamma/|k|$ in velocity~\cite{Fiorillo:2026att}. To locate it, we write the dispersion relation in the form~$(I_0-1)(I_2+1)=I_1^2$, with~$I_n=\int\dd v\,v^nG/(\omega-vk)$. For real~$\omega$ with~$v_r$ inside~$[-1,1]$ the integrals need the Landau prescription, which gives each~$I_n$ an imaginary part proportional to~$v_r^nG(v_r)/|k|$. The imaginary part of the dispersion relation is then~$G(v_r)/|k|$ times a real integral, so a real root needs~$G(v_r)=0$, unless that integral vanishes. A marginally stable mode with~$|v_r|<1$ is therefore resonant at the crossing~\cite{Abbar:2017pkh,Capozzi:2019lso,Fiorillo:2024uki}. Just inside the band the growth rate is~$-G(v_r)$ times the factor~$\pi|k|B_K/Q$ of Eq.~\eqref{eq:weak} below, the inverse-Landau growth rate~\cite{Fiorillo:2024uki}. A growing mode is therefore resonant on the minority side where~$Q>0$ and on the majority side where~$Q<0$.

A mode is resonant when~$\gamma\ll|k|$. It then acts on a narrow range of velocities, of width of order~$\gamma/|k|$, and only the neutrinos in that range respond strongly to it. A mode is reactive when~$\gamma\gtrsim|k|$. Its resonance is then as wide as the whole range of velocities, and it acts on all velocities alike. Deeper in the band~$\gamma/|k|$ grows, and where the band reaches~$k=0$, $\gamma/|k|\to\infty$ and the modes there are reactive.

Resonant and reactive describe single modes. An instability is ``weak'' when most of its modes are resonant, i.e., have~$\gamma\ll|k|$, and ``strong'' when most of them are reactive. This is a property of the modes, and it is distinct from the depth of the crossing (Sec.~\ref{sec:approx}), which measures how much lepton number the minority side holds. Resonant modes each act on their own narrow range of velocities, so that many of them together can relax a continuum of velocities, which is the quasi-linear picture of Sec.~\ref{sec:golden}. Reactive modes instead drive all neutrinos coherently. In practice we call an instability weak when its fastest mode has~$\gamma<|k|$.

Two beams, $G=a\delta(v-1)-b\delta(v+1)$ with each delta counted in full at the end point, are the model of Refs.~\cite{Chakraborty:2016lct,Capozzi:2017gqd,Fiorillo:2024qbl,Liu:2025muc}. Their dispersion relation is~$\omega^2=k^2-4ab$, so the band is~$|k|<2\sqrt{ab}$. Inside it~$\omega_R=0$ and~$\gamma=\sqrt{4ab-k^2}$, at most~$\gamma_{\max}=2\sqrt{ab}$. For~$a=1$ and~$b=\tfrac12$ the boxes of Ref.~\cite{Liu:2025muc} have~$L=4$ (one band mode), $25$ ($11$ band modes) and~$1000$ ($450$ band modes). A beam at~$v=\pm1$ has the detuning~$|k|$ (Sec.~\ref{sec:frames}), which is smaller than~$\gamma$ over most of the band. So most modes are reactive, and both beams lie inside their~resonance. Each beam is therefore driven coherently, as a single spin, by nearly every mode, and no narrow resonance in velocity is shared by many modes. This is why two beams swing as a pendulum (Sec.~\ref{sec:break}), and why we expect them to dephase rather than depolarize (Sec.~\ref{sec:twobeam}).

\subsection{Lab frame and corotating frame}\label{sec:frames}

We use two frames, which share~$\ethree$. In the lab frame, where Eq.~\eqref{eq:eom} is written, the transverse axes are fixed, and each neutrino also precesses about the longitudinal field, at the rate~$G_0-vG_1$. We remove this precession for all velocities at once by a global phase, a rotation of the transverse axes by the angle~$G_0t-G_1x$. Along the path~$x=x_0+vt$ of a neutrino this angle grows at the rate~$G_0-vG_1$, which is the rate of its precession, for every~$v$. Only~$\mathbf h$ is then left, and a mode becomes~$e^{\ii(kx-\omega t)}$, in the shifted~variables
\begin{equation}
k=K+G_1,\qquad \omega=\Omega+G_0,\quad\text{so}\quad \omega_R=\Omega_R+G_0 ,
\label{eq:shifts}
\end{equation}
the constant shift of~$(K,\Omega)$ of Refs.~\cite{Izaguirre:2016gsx,Capozzi:2017gqd}. As the gas relaxes, we replace~$G_n$ by~$\langle M_n\rangle$ in~Eq.~\eqref{eq:shifts}.

The corotating frame rotates with one mode. Along the path of a neutrino of velocity~$v$, $\mathbf h_K$ rotates at the rate~$Kv-\Omega_R$, while the neutrino precesses at~$G_0-vG_1$. In axes~$\tilde{\mathbf e}_1$, $\tilde{\mathbf e}_2$ that corotate with~$\mathbf h_K$ along this path, as in magnetic resonance and as in Ref.~\cite{Fiorillo:2026att} for one wave, the field~$\mathbf h_K$ is static, and the neutrino precesses~about
\begin{equation}
\tilde\vH=\Delta_K\ethree+\mathbf h_K,\qquad \Delta_K=\omega_R-kv .
\label{eq:Htilde}
\end{equation}
The longitudinal field~$\Delta_K$, the ``detuning'', is the difference of the two rates, $(G_0-vG_1)-(Kv-\Omega_R)$. Each mode has its own corotating frame, so we write sums over modes in the shifted variables [Fig.~\ref{fig:spins}(a)]. In them a neutrino with initial position~$x_0$ is driven by mode~$K$ with the phase~$e^{\ii(kx_0-\Delta_Kt)}$, since~$kx-\omega_Rt=kx_0-\Delta_Kt$ along its path. A flavor vector is the same in both frames, so only the axes and the effective field of the corotating frame are denoted with a~tilde.

\subsection{One mode: resonance, tilt and parcel}\label{sec:onemode}

Equation~\eqref{eq:Htilde} has three consequences [Fig.~\ref{fig:spins}(b)--(d)]. First, a neutrino with the velocity of the wave,~$v=v_r$, has~$\Delta_K=0$ and precesses about the static transverse field~$\mathbf h_K$, repeatedly turning over [Fig.~\ref{fig:spins}(b)]; this neutrino is resonant. Since the mode grows at the rate~$\gamma$, the resonance has a width~$\gamma/|k|$ in velocity. A single mode of amplitude~$|\mathbf h_K|$ reverses a resonant spin and returns~it~\cite{Fiorillo:2026att}. It turns over appreciably only the spins with~$|\Delta_K|\lesssim|\mathbf h_K|$, a range~$|\mathbf h_K|/|k|$ in velocity, of order~$\gamma/|k|$ once the mode saturates. This range is linear in the amplitude, whereas the trapping width of a particle in a plasma wave grows as its square~root.

Second, far from resonance, for~$|\Delta_K|\gg|\mathbf h_K|$, as the wave~$\mathbf h_K$ grows, the spin is adiabatically dragged by~$\tilde\vH$ and is tilted by the angle~$\theta\simeq|\mathbf h_K|/|\Delta_K|$ [Fig.~\ref{fig:spins}(c)]. The tilting is reversible, since the spin would return to~$\pm\ethree$ if the wave went away~slowly.

Third, a parcel of resonant neutrinos can lose its lepton number irreversibly. Its transverse part averages to zero over~$x_0$, except for a uniform mode, $K=0$, if it lies in the band, and this makes transverse ($T_2$) relaxation trivial. With many modes the lepton number of the parcel is a sum of many oscillating terms. For a discrete set of velocities this sum dephases, i.e., it decays as its terms go out of phase, but the initial state is retained in the fine structure, and the sum can grow back. If the velocities form a continuum and the modes overlap, the frequencies of these terms, i.e., the detunings~$\Delta_K$, form a continuum. The sum then becomes an integral over frequencies, and by the Riemann--Lebesgue lemma it decays irreversibly. Such an irreversible decay is depolarization [Fig.~\ref{fig:spins}(d)]. Unlike dephasing, this loss of coarse-grained polarization settles and does not depend on the numerical precision of the~calculation.

\subsection{Two approximations}\label{sec:approx}

We follow the modes beyond linear theory, until they saturate. For this we make two approximations, both for a shallow crossing, $I_-\ll I_+$, where the minority side holds little lepton number. We borrow the terms shallow and deep from Ref.~\cite{Yi:2019hrp}, which classified crossings as shallow, moderate or deep, but we measure depth by~$I_-/I_+$. A crossing is shallow when this ratio is small, and deep when it is~$0.2$ or more. A shallow crossing and a weak instability (Sec.~\ref{sec:band}) are the assumptions of this paper, and for them we expect the theory to work. A deep crossing or a strong instability, i.e., one that is not weak, goes beyond these assumptions, and there we do not expect the theory to work. If the theory nevertheless agrees with the simulations there, this raises a question rather than settling one: why does the method work where its approximations do not strictly hold? We examine this question in Sec.~\ref{sec:deep}. For the same reason, simulations of deep crossings or strong instabilities are drawn pale in our figures (Sec.~\ref{sec:numerics}), to signal that their successes and their failures alike should be taken with some~skepticism.

First, we freeze the longitudinal field at its initial value, $G_0-vG_1$ with~$G_n=\int\dd v\,v^nG$. B20b anticipated this approximation by taking~$\langle M_1\rangle$ approximately constant~\cite{Bhattacharyya:2020jpj}, and Ref.~\cite{Fiorillo:2026att} makes it for weak instabilities, on the grounds that a weak instability distorts the distribution only~weakly. We now make this quantitative for a shallow crossing, where lepton-number conservation bounds the distortion by the lepton number of the minority side. The changes of~$M$ are second order in~$\mathbf h$ at any instant, but they accumulate until the minority side depolarizes. The field~$M_0-vM_1=\int\dd v'\,(1-vv')M(v')$, however, is an integral over all velocities, so it changes only by the lepton number that moves, which is~$I_-$ on each side. Averaged over the box, $\langle M_0\rangle=G_0$~and
\begin{equation}
\begin{aligned}|\langle M_1\rangle-G_1|&=\Big|\int\dd v\,v\,\big(\langle M\rangle-G\big)\Big|\\&\le\int\dd v\,\big|\langle M\rangle-G\big|\simeq2I_-,\end{aligned}
\label{eq:M1bound}
\end{equation}
a fraction of order~$I_-/I_+$ of the field.

What matters for the relaxation rate is the shift of a detuning against the linewidth~$\gamma$, not against the field, and~$2I_-$ can exceed~$\gamma$. Where~$\gamma\lesssim|k|$ the change of~$\Omega_R$ partly offsets that of~$v\langle M_1\rangle$ in the detuning.

Second, as in quasi-linear theory for a flavor plasma~\cite{Fiorillo:2024qbl}, each mode responds to the box-averaged distribution and evolves on its own. Only its growth rate~$\gamma$ changes. The frequency~$\Omega_R$ is set by the whole distribution and changes only at order~$I_-/I_+$, while~$\gamma$ is set by the resonant minority neutrinos, which strongly depolarize, as noted for a single wave in Ref.~\cite{Fiorillo:2026att}.

\section{Why the Pendulum Breaks}\label{sec:break}

\subsection{The long wait}\label{sec:wait}

Consider a single mode~$K$, the ``main'' mode, seeded with a small amplitude~$\varepsilon$. Along~$x$ it rotates the transverse field about~$\ethree$ by the angle~$Kx$. In the frame rotated about~$\ethree$ by the same angle~$Kx$ at each~$x$, the ``rotated frame'', the mode no longer depends on~$x$, and the problem becomes homogeneous. Equation~\eqref{eq:eom} has the same form there, with the field~$\vH_{\rm rot}=\vP_0-v\vP_1-vK\ethree$. Its last term comes from the rotation of this frame, by the angle~$Kx$ at each~$x$. As noted in Refs.~\cite{Duan:2021woc,Liu:2025muc,Fiorillo:2026jgw}, a solution that does not depend on~$x$ in the rotated frame is a single helical wave in the~lab. The initial state, with every~$\vP$ along~$\ethree$, is a fixed point of this problem. For~$K$ in the band it is unstable, like a pendulum standing upright, with a growing and a decaying direction at the rates~$\pm\gamma$~\cite{Fiorillo:2026jgw}.

The mode grows from the seed, makes one large swing and returns close to the initial state. There it waits a long time before the next swing. We call this long stretch the ``wait'', and the brief excursion the ``swing''. For two beams the motion is exactly periodic~\cite{Liu:2025muc}, the slow bipolar pendulum with the term~$-vK\ethree$ in the role of the vacuum term~\cite{Chakraborty:2016lct}. For a weakly unstable continuum it is nearly periodic~\cite{Fiorillo:2026att}.

We obtain the length of the wait from the motion near the upright position. The orbit that starts exactly upright, with~$\varepsilon=0$, waits there forever. Near this position the components~$u_\pm$ along the growing and decaying directions obey~$\dot u_\pm=\pm\gamma u_\pm$, so their product~$u_+u_-$ does not change. This product measures how far the energy of the orbit lies from that of the orbit with~$\varepsilon=0$, and since energy is conserved it is unchanged through the swing as well. A seed of amplitude~$\varepsilon$ has~$u_+\sim u_-\sim\varepsilon$, so its energy differs from that of the orbit with~$\varepsilon=0$ by an amount of order~$\varepsilon^2$, and on every return the orbit passes the upright position at a distance of about~$\varepsilon$. It takes a time~$\gamma^{-1}\ln(1/\varepsilon)$ to come in along the decaying direction, and as long again to leave along the growing one, so the wait~lasts
\begin{equation}
T_{\rm wait}\simeq\frac2\gamma\ln\frac1\varepsilon ,
\label{eq:wait}
\end{equation}
while the swing takes a time of order~$1/\gamma$ for any value of the seed. The same long wait and brief swing were noticed for the bipolar pendulum~\cite{Dasgupta:2007ws} and for the simplest fast system, a particle in a quartic potential, whose onset and waiting times depend on the seed only logarithmically~\cite{Dasgupta:2017oko}.

\subsection{Growth of the sidebands}\label{sec:sidebands}

\begin{figure}[t]
\includegraphics[width=\columnwidth]{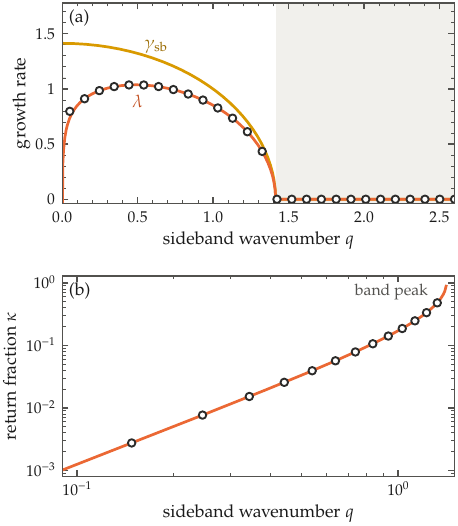}
\caption{A sideband on the two-beam pendulum ($a=1$, $b=\tfrac12$): theory (orange) against numerics (symbols; Appendix~\ref{app:num}). (a) Period-averaged growth rate~$\lambda(q)$, Eqs.~\eqref{eq:lam} and~\eqref{eq:kappa}, for~$K$ at the band peak and seed~$\varepsilon=10^{-3}$ (period~$T=11.9$), below the linear rate~$\gamma_{\rm sb}(q)$ of Eq.~\eqref{eq:gsb} (gold). Outside the band (shaded)~$\lambda$ vanishes to numerical accuracy. (b) Return fraction~$\kappa(q)$, Eq.~\eqref{eq:kappa}, at the band peak, with numerical values at~$\varepsilon=10^{-4}$; it vanishes as~$q^2/8$.}
\label{fig:sideband}
\end{figure}

During the wait the gas is the original unstable gas to accuracy~$\varepsilon$, so every other band mode grows at its linear rate, as if the main mode were not there. A small perturbation~$e^{\ii qx}$ of the pendulum in the rotated frame, a ``sideband'', is in the lab a pair of waves at~$K+q$ and~$K-q$. In each wait it grows at the larger of their linear~rates,
\begin{equation}
\gamma_{\rm sb}(q)=\max\{0,\,\gamma(K+q),\,\gamma(K-q)\}.
\label{eq:gsb}
\end{equation}
The zero is for a sideband whose two waves both lie outside the band. For two beams the dispersion relation is then a quadratic with real roots, so these waves only oscillate during the wait and do not grow. The swing is brief, but it imparts an impulse, and the sideband retains a fraction~$\kappa(q)$ of what free growth over the period would give, its ``return fraction''. Over one period~$T$ the sideband therefore grows at the average~rate
\begin{equation}
\lambda(q)=\gamma_{\rm sb}(q)-\frac{\ln[1/\kappa(q)]}{T},
\label{eq:lam}
\end{equation}
below~$\gamma_{\rm sb}$ by the loss at the swing, $\ln(1/\kappa)/T$. Since~$\kappa$ does not depend on the seed, as we show next, this loss vanishes as the seed is made small. Equation~\eqref{eq:lam} holds wherever the sideband grows, i.e., where~$\kappa\,e^{\gamma_{\rm sb}T}\gg1$.

To see why~$\kappa$ does not depend on the seed, we take the pendulum~$\vP^{(0)}(t)$ at~$K$, with period~$T$, in the rotated frame, where it is uniform in~$x$, and add a perturbation~$\mathbf a(t)e^{\ii qx}+\mathrm{c.c.}$ Linearizing Eq.~\eqref{eq:eom}, we~find
\begin{equation}
\begin{split}
\partial_t\mathbf a&=-\ii qv\,\mathbf a+\vH^{(0)}_{\rm rot}\!\times\mathbf a+(\mathbf a_0-v\,\mathbf a_1)\!\times\vP^{(0)} ,\\
\vH^{(0)}_{\rm rot}&=\vP^{(0)}_0-v\vP^{(0)}_1-vK\ethree .
\end{split}
\label{eq:sideband}
\end{equation}
The three terms on the right are the streaming of the perturbation, its precession about the field of the pendulum, and the field of the perturbation acting on the pendulum. The combinations~$a^{1}+\ii a^{2}$ and~$a^{1*}+\ii a^{2*}$ are the lab waves at~$K+q$~and~$K-q$.

During the wait the pendulum is close to the initial state, so Eq.~\eqref{eq:sideband} is nearly the linear problem~\eqref{eq:disp} at~$K\pm q$, and it amplifies~$\mathbf a$ by~$e^{\gamma_{\rm sb}T_{\rm wait}}$. The two ends of the wait, where the pendulum approaches and leaves the initial state exponentially, add a factor that does not depend on the seed. So does the swing, which lasts a time of order~$1/\gamma$ and, for a small seed, is the same at every seed. Since~$T-T_{\rm wait}$ does not depend on the seed either, the multiplier per period is~$\kappa\,e^{\gamma_{\rm sb}T}$ with~$\kappa$ independent of the seed, which defines~$\kappa$ and gives Eq.~\eqref{eq:lam}. Figure~\ref{fig:sideband} confirms this for the two-beam pendulum (Appendix~\ref{app:num}): outside the band~$\lambda$ vanishes, and inside it~$\kappa(q)$ does not depend on the~seed.

At small~$q$ we can say two things about~$\kappa$. First, at~$q=0$ the sideband is merely the pendulum itself shifted in time, a Goldstone mode. After each swing the lepton number returns, and since each flavor vector preserves its length, the transverse part shrinks back to the size of the seed. So this mode neither grows nor decays over a period, and Eq.~\eqref{eq:lam} gives~$\kappa(0)=e^{-\gamma T}\sim\varepsilon^2$, which vanishes as the seed is made small. Second, $\kappa$ is even in~$q$, because the perturbations at~$\pm q$ are complex conjugates of each other, made of the same pair of waves. For two beams~$\kappa\propto q^2$, with no other zero in the band [Sec.~\ref{sec:kappa}, Fig.~\ref{fig:sideband}(b)].

So the pendulum suppresses its nearest~neighbors. Also for colliding beams that are not aligned, a numerical linear analysis finds growing modes, at an illustrative wavenumber, above a small misalignment~\cite{Kost:2026ckc}. Because~$\kappa$ vanishes at~$q=0$, the loss at the swing sets a scale for the breakup, which linear theory does not give (Sec.~\ref{sec:consequences}).

Inhomogeneous perturbations were found numerically to end the slow flavor pendulum~\cite{Mangano:2014zda,Martin:2019kgi}. For the fast pendulum, B20a found that the swings die out in simulations~\cite{Bhattacharyya:2020dhu}. In a simulation of Ref.~\cite{Duan:2021woc} with a shallow crossing, seeded with one wave, the swings damped and then partly grew back. That inhomogeneous disturbances disrupt the fast pendulum was stated in Ref.~\cite{Fiorillo:2023hlk}, where a flavor soliton was seen to break up on the time scale of its unstable~modes. Our new contribution here is the split of the sideband growth into the wait and the swing, the return fraction that does not depend on the seed, its~$q^2$ law, and the breakup scale that follows from~them.

\subsection{Exact return fraction for two beams}\label{sec:kappa}

For two beams, unlike a continuum, $\kappa$ is known exactly, because the system is integrable (Sec.~\ref{sec:twobeam}). We mark each mode by the point~$z=k+\ii\gamma$, and its decaying partner by the mirror image~$\bar z$. Stable modes lie on the real axis, and for two beams the unstable ones lie on the half circle~$|z|=2\sqrt{ab}$. As the seed goes to zero the pendulum has an infinitely long wait and thus only a single swing~\cite{Dasgupta:2017oko}, like a soliton~\cite{Fiorillo:2023hlk}. A sideband passes through this swing as the same mode, multiplied by a transmission factor~$F(z_s)$, just as a wave crosses a reflectionless~$\mathrm{sech}^2$ well in quantum mechanics. Its~$q$ does not change, because in the rotated frame the pendulum is uniform in~$x$, and~$F$ depends analytically on the point~$z_s$ of the~sideband.

We find~$F$ from three of its properties. A stable mode only has its phase shifted, so~$|F|=1$ on the real axis. At~$z_s=z_K$ the sideband is the Goldstone mode of Sec.~\ref{sec:sidebands}, so~$F$ vanishes there. The swing is a single soliton, so this is the only zero, and it is a double zero, because a linear mode is quadratic in the eigenfunctions of the associated scattering problem. Since~$|F|=1$ on the real axis, a double zero at~$z_K$ comes with a double pole at the mirror point~$\bar z_K$, and up to a phase~$F=[(z_s-z_K)/(z_s-\bar z_K)]^2$. The return fraction~$\kappa=|F|$ is thus the squared ratio of the distances from~$z_s$ to the main mode and to its mirror image. On the half circle, $k=2\sqrt{ab}\cos\vartheta$ and~$\gamma=2\sqrt{ab}\sin\vartheta$, and this ratio~is
\begin{equation}
\kappa=\frac{\sin^2[(\vartheta_K-\vartheta_s)/2]}{\sin^2[(\vartheta_K+\vartheta_s)/2]},
\label{eq:kappa}
\end{equation}
with~$\vartheta_K$ and~$\vartheta_s$ the angles of the main mode and of the faster sideband; written in these angles, $\kappa$ does not depend on~$a/b$. The swing only delays the sideband, by~$\ln(1/\kappa)/\gamma_{\rm sb}$.

For small~$q$ we obtain~$\vartheta_s-\vartheta_K\simeq\mp q/\gamma_K$ and~$\kappa\simeq ab\,q^2/\gamma_K^4$, which is~$q^2/8$ at the band peak. Equation~\eqref{eq:kappa} reproduces the numerical values of Fig.~\ref{fig:sideband}(b) up to corrections of~order~$\varepsilon^2$.

\begin{figure}[t]
\includegraphics[width=\columnwidth]{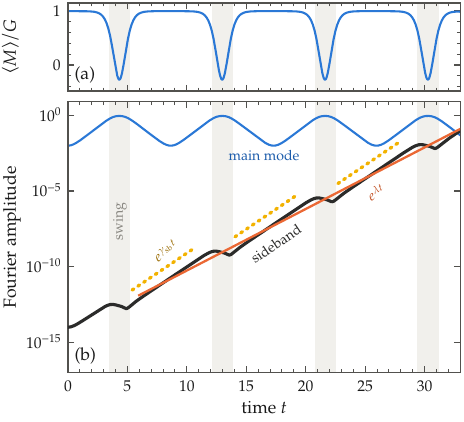}
\caption{Equation~\eqref{eq:lam} in the full nonlinear equations, while the sideband is small. A two-beam simulation with~$a=1$, $b=\tfrac12$ and box length~$L=8$ (3 band modes) is seeded with the mode~$K=-2\pi\cdot2/L$ at amplitude~$10^{-2}$ and its neighbor~$K+q$, with~$q=2\pi/L$, at~$10^{-14}$. (a) The lepton number~$\langle M\rangle/G$ of the minority beam stays near its initial value during each wait and dips through zero at each swing (shaded). (b) Blue: the main mode. Black: the Fourier amplitude of the neighbor, which grows at the linear rate~$\gamma_{\rm sb}$ during each wait (gold dotted, offset upward for clarity) and decays during each swing. Orange: the period-averaged growth~$e^{\lambda t}$, with~$\lambda$ from Eq.~\eqref{eq:lam}.}
\label{fig:boxtest}
\end{figure}

\subsection{Test in a simulation}\label{sec:boxtest}

Figure~\ref{fig:boxtest} tests Eq.~\eqref{eq:lam} in the full nonlinear equations, while the sideband is small. In a two-beam simulation we seed one band mode and, much more weakly, its neighbor. During each wait the neighbor grows at~$\gamma_{\rm sb}$, and during each swing it decays. Over each period it grows by the factor~$e^{\lambda T}$ that Eq.~\eqref{eq:lam} predicts, with no adjustable parameter. Once the sideband is of order one, Eq.~\eqref{eq:lam} no longer~applies.

\subsection{Consequences}\label{sec:consequences}

Whether the pendulum survives depends on how many band modes the box holds. If~$\NB=1$ there is no sideband to grow, and the wave swings indefinitely, as in the first simulation of Ref.~\cite{Liu:2025muc}. In a velocity continuum even a single wave does not swing forever, because neutrinos near resonance do not return exactly; it is estimated to last about~$k^2/\gamma^2$ swings~\cite{Fiorillo:2026att}, which is many for a weak instability. If~$\NB\ge2$, each neighbor of the main mode gains a factor~$\kappa\,e^{\gamma_{\rm sb}T}$ per swing and, when the seeds are comparable, overtakes the main mode within a swing or~two.

For two beams~$\kappa\propto q^2$, so the loss at the swing, $\ln(1/\kappa)/T$, grows without bound as~$q\to0$, and the fastest sideband has a finite~$q_*$, the maximum of~$\lambda(q)$. At the peak of the two-beam band~$\gamma_{\rm sb}=\sqrt{\gamma_{\max}^2-q^2}$, and maximizing Eq.~\eqref{eq:lam} with the exact~$\kappa$ of Eq.~\eqref{eq:kappa} we~find
\begin{equation}
q_*^2=\frac{2\gamma_{\max}}{T}\simeq\frac{\gamma_{\max}^2}{\ln(1/\varepsilon)},
\label{eq:qstar}
\end{equation}
where the second form assumes~$T\simeq T_{\rm wait}$. For a seed~$\varepsilon=10^{-3}$ this gives~$q_*\simeq0.5$, the maximum in Fig.~\ref{fig:sideband}(a). The breakup scale is thus the beat length~$2\pi/q_*\simeq(2\pi/\gamma_{\max})\sqrt{\ln(1/\varepsilon)}$, i.e., some~$15$ to~$25$ growth lengths~$1/\gamma_{\max}$ for seeds from~$10^{-3}$ to~$10^{-7}$, independent of the box and only logarithmically dependent on the~seed.

The pendulum is therefore a property of boxes shorter than~$2\pi/|\band|$, in which the discrete~$q$ leaves no sideband in the band. A longer region, which a periodic box models only for a limited time~\cite{Martin:2021xyl,Richers:2022bkd}, holds sidebands in the band. They grow if they are not first carried out of the region, i.e., if~$L\gg|v_{\rm gr}|/\gamma$, with~$v_{\rm gr}$ the group velocity of the band, as for an absolute instability~\cite{Capozzi:2017gqd}. A shallow crossing gives a convective instability~\cite{Yi:2019hrp,Martin:2019gxb}, and so, as argued in Ref.~\cite{Fiorillo:2025ank}, does any sufficiently weak~instability. In nature the role of~$L$ is played by the length over which the distribution is nearly uniform. Near a supernova neutrinosphere this length can be kilometers, against~$\mu^{-1}$ of a centimeter or less, so even a band as narrow as~$|\band|\sim0.1\,\mu$ holds~$\NB\gtrsim10^3$~modes.

\section{Two Beams Are Integrable}\label{sec:twobeam}

\subsection{Integrability}\label{sec:integrable}

For two beams, Eq.~\eqref{eq:eom} has a conserved quantity for every value of a continuous parameter. These conserved quantities are one reason why we expect two beams in a periodic box to dephase rather than depolarize (Sec.~\ref{sec:dephasing}). With~$\mathbf R(x,t)$ and~$\mathbf L(x,t)$ the flavor vectors of the beams moving at~$v=+1$ and~$v=-1$, the equation~reads
\begin{equation}
(\partial_t+\partial_x)\mathbf R=2\mathbf L\times\mathbf R,\qquad
(\partial_t-\partial_x)\mathbf L=2\mathbf R\times\mathbf L ,
\label{eq:lightcone}
\end{equation}
i.e., each beam streams at the speed of light and precesses about the other. Its simplest solutions are trivially integrable. Homogeneous beams precess rigidly about~$\mathbf R+\mathbf L$, and a single wave, the pendulum of Sec.~\ref{sec:break}, has two degrees of freedom and two conserved quantities. In a box the system has two spins at every point and needs infinitely many conserved~quantities.

The conserved quantities come from a geometric picture, in which the flavor vector of each beam is interpreted as the rotation vector, i.e., the angular velocity, of a set of axes. Along a right-moving ray the derivative is~$\partial_+=\partial_t+\partial_x$, and along a left-moving ray it is~$\partial_-=\partial_t-\partial_x$. Axes~$\mathbf e$ that rotate as~$\partial_\pm\mathbf e=\boldsymbol\Omega_\pm\times\mathbf e$ along the two rays exist if they come back to their original orientation around any small loop of rays. Around such a loop the rates change along the sides, and the two rotations do not commute, so the axes come back only if the two effects~cancel,
\begin{equation}
\partial_-\boldsymbol\Omega_+-\partial_+\boldsymbol\Omega_-=\boldsymbol\Omega_-\times\boldsymbol\Omega_+ .
\label{eq:compat}
\end{equation}
We take~$\boldsymbol\Omega_+=4\mathbf L/(1-\nu)$ and~$\boldsymbol\Omega_-=4\mathbf R/(1+\nu)$, with~$\nu\ne\pm1$ a constant; for~$\nu=0$ they are~$4\mathbf L$ and~$4\mathbf R$. Equation~\eqref{eq:lightcone} gives~$\partial_-\boldsymbol\Omega_+=8\,\mathbf R\times\mathbf L/(1-\nu)$ and~$\partial_+\boldsymbol\Omega_-=-8\,\mathbf R\times\mathbf L/(1+\nu)$, so both sides of Eq.~\eqref{eq:compat} equal~$16\,\mathbf R\times\mathbf L/(1-\nu^2)$, and the axes exist for every~$\nu$. The same holds for two beams with any velocities~$v_1\ne v_2$, with the coupling~$2$ replaced~by~$1-v_1v_2$.

Each value of~$\nu$ gives a conserved angle. At a fixed time we carry the axes once around the box along~$x$, and they come back rotated by an angle that depends on~$\nu$. A trip around the box at a later time, together with the two stretches of time at~$x=0$ and~$x=L$, closes a loop around which the axes come back unrotated, and these two stretches are the same, since the box is periodic. So the later rotation is the earlier one expressed in rotated axes, and its axis changes but its angle does not. Two beams in a periodic box thus have a one-parameter family of conserved quantities, as an integrable system~does.

These equations, and their integrability, are known from nonlinear optics. Up to normalization, Eqs.~\eqref{eq:lightcone} are the equations for the polarizations (Stokes vectors) of two light beams counter-propagating in an isotropic medium with a cubic nonlinearity, studied by Tratnik and Sipe and by Zakharov and Mikhailov in 1987~\cite{Tratnik:1987ps,Zakharov:1987pd}. In the isotropic case, which is ours, such equations form the so-called principal chiral field, which is integrable by inverse scattering~\cite{Zakharov:1973pp}. Zakharov and Mikhailov treat the more general anisotropic case in Ref.~\cite{Zakharov:1987pd}, and integrable models of nonlinear optics are reviewed in Ref.~\cite{Maimistov:2000cim}. The rotating axes above are an elementary way to see this integrability. Our new contribution is the observation that the one-dimensional, axially symmetric fast two-beam neutrino system is this optical system, together with its consequences for the return fraction (Sec.~\ref{sec:kappa}) and for relaxation (Sec.~\ref{sec:dephasing}).
This integrability differs from that of the \emph{homogeneous} fast system, whose Gaudin invariants were found for the slow system~\cite{Pehlivan:2011hp} and carried over to the fast one~\cite{Fiorillo:2023mze}, and it is more subtle. There a finite set of spins has a finite set of invariants, whereas here a field of spins in space and time has a continuous family of them, which follows from the zero-curvature condition of Eq.~\eqref{eq:compat}.

\subsection{Dephasing or depolarization}\label{sec:dephasing}

A box average that falls to zero may be dephasing, which can grow back, or depolarization, which settles and does not depend on the numerical precision of the calculation (Sec.~\ref{sec:onemode}). For two beams in a periodic box we expect the first, for three~reasons.

First, the system is integrable, so we do not expect it to be chaotic or to thermalize. The relaxation reported in two-beam simulations does not contradict this. Fiorillo and Raffelt report that in the asymmetric case the minority beam reaches equipartition~\cite{Fiorillo:2024qbl}, and Liu et al.\ that their simulations pass from coherent recurrences to chaotic evolution and effectively irreversible relaxation as the number of unstable modes grows to~$450$~\cite{Liu:2025muc}. Both report single simulations, and a box average that falls to zero while the length of every~$\vP$ is conserved is also what dephasing~gives.

Second, the late state of our two-beam simulations does not converge as the time step is refined. Since the lattice breaks the integrability of Eq.~\eqref{eq:lightcone}, this sensitivity does not by itself tell dephasing from chaotic relaxation. The same solver, by contrast, brings a continuum simulation with a comparable number of modes to a settled state that does not depend on the time step~(Appendix~\ref{app:num}).

Third, a beam has a single velocity and responds coherently instead of relaxing. The band modes drive it at detunings spread over no more than about~$2\gamma_{\max}$, comparable to the rate at which they rotate it, so the drive on it does not decorrelate (Sec.~\ref{sec:validity}).
\section{The Depolarization Window}\label{sec:continuum}

We derive the rate at which the waves relax the lepton number, estimate the window criterion for this relaxation, and test it in simulations.

\subsection{Quasi-linear theory as a golden rule}\label{sec:golden}

We follow one spin, driven by many waves, to second order in the drive, as in the derivation of Fermi's golden rule, and then average over a parcel. We assume that the drive on a neutrino decorrelates before it has rotated the spin appreciably; in Sec.~\ref{sec:validity} we ask when a box provides such a drive. Relaxation also needs a velocity continuum, which a grid of velocity bins provides while many bins lie within each resonance width, i.e., $\Delta v\ll\gamma/|k|$, and only until its recurrence time~(Appendix~\ref{app:num}).

Consider a neutrino of velocity~$v$ with initial position~$x_0$. In the shifted variables (Sec.~\ref{sec:frames}) the longitudinal field is removed, and only the transverse field~$\mathfrak h$ acts on the neutrino. Along its path Eq.~\eqref{eq:eom}~becomes
\begin{equation}
\frac{\dd\mathfrak p}{\dd t}=-\ii\,\mathfrak h\,M,\qquad\frac{\dd M}{\dd t}=\Im\big(\mathfrak h^*\mathfrak p\big).
\end{equation}
The transverse part~$\mathfrak p$ is thus first order in~$\mathfrak h$, and the lepton number~$M$, which changes through the product~$\mathfrak h^*\mathfrak p$, changes at second order.

In the box we expand the transverse part of the zeroth moment in modes as~$\mathfrak p_0=\sum_K\mathfrak p_{0,K}\,e^{\ii Kx}$, and call~$y_K=|\mathfrak p_{0,K}|^2$ the power of mode~$K$. The field at velocity~$v$ is~$\mathfrak p_0-v\mathfrak p_1$, so we also need the first moment~$\mathfrak p_1$. For a mode~$e^{\ii(Kx-\Omega_Kt)}$ the continuity equation~$\partial_t\vP_0+\partial_x\vP_1=0$ gives~$\mathfrak p_{1,K}=(\Omega_K/K)\,\mathfrak p_{0,K}$. The field that mode~$K$ exerts at~$v$ is therefore~$\mathfrak p_{0,K}(1-v\Omega_K/K)$, and its squared magnitude is~$y_KB_K$, with the form~factor
\begin{equation}
B_K=\Big|1-\frac{\Omega_Kv}{K}\Big|^2
\end{equation}
and the complex frequency~$\Omega_K$. The form factor measures how strongly mode~$K$ couples to neutrinos of velocity~$v$. Along the path, in the shifted variables, the phase of mode~$K$ is~$kx_0-\Delta_Kt$ (Sec.~\ref{sec:frames}), so the drive on the neutrino~is
\begin{equation}
\mathfrak h(t)=\sum_K\sqrt{y_KB_K}\;e^{\ii(kx_0+\phi_K-\Delta_Kt)},
\end{equation}
where~$\phi_K$ is a constant phase and the amplitude~$\sqrt{y_KB_K}$ grows~as~$e^{\gamma_Kt}$.

Initially the spin is along~$\pm\ethree$, with~$M=G$. To first order in the drive, $M$ stays at~$G$, and the equation for~$\mathfrak p$ integrates~to
\begin{equation}
\mathfrak p(t)=-\ii M\int_0^\infty\dd\tau\,\mathfrak h(t-\tau).
\end{equation}
We have extended the integral over the past to~$\tau\to\infty$, because the drive at the earlier time~$t-\tau$ was weaker by~$e^{-\gamma_K\tau}$. In doing so we neglect the transverse part left from the seed, which is smaller by~$e^{-\gamma_Kt}$. For one mode the integral gives~$\mathfrak p=G\mathfrak h_K/(\Delta_K+\ii\gamma_K)=G\mathfrak h_K/(\omega-kv)$, which is the linear mode of Eq.~\eqref{eq:disp}. At first order, therefore, each spin follows the unstable modes. Inserting this~$\mathfrak p$ into the equation for~$M$ gives the change of the lepton number at second~order,
\begin{equation}
\frac{\dd M}{\dd t}=-M\,\Re\int_0^\infty\dd\tau\,\mathfrak h^*(t)\,\mathfrak h(t-\tau),
\end{equation}
so the rate is set by how the drive is correlated with its own~past.

Now we average over the parcel, i.e., over~$x_0$ at fixed~$v$. In the product~$\mathfrak h^*(t)\mathfrak h(t-\tau)$, a cross term of two modes~$K\ne K'$ contains the factor~$e^{\ii(k'-k)x_0}$. Since~$k'-k=K'-K$ is a nonzero multiple of~$2\pi/L$, this factor averages to zero over the box. The cross terms therefore vanish exactly, for any phases~$\phi_K$. This needs one growing mode at each~$K$. Its decaying partner falls behind by~$e^{-2\gamma t}$, whereas modes that share a~$K$ average out only in time, as Johns and Kost note for the quasi-linear rate~\cite{Johns:2025yxa}. What is left is the correlation of the~drive,
\begin{equation}
C(\tau)\equiv\langle \mathfrak h(t)\,\mathfrak h^*(t-\tau)\rangle=\sum_Ky_KB_K\,e^{-\ii\Delta_K\tau-\gamma_K\tau},
\label{eq:corr}
\end{equation}
with~$y_K$ taken at the time~$t$. Each mode gives a term that oscillates in~$\tau$ at its detuning and decays at its growth rate, because the mode was weaker in the past. The parcel average of~$\mathfrak h^*(t)\mathfrak h(t-\tau)$ is~$C^*(\tau)$, which has the same real part. On the right-hand side~$M=G$ at this order, and we write~$\langle M\rangle$ instead, so that the rate follows the parcel as it slowly changes. The lepton number of a parcel then relaxes~as
\begin{equation}
\partial_t\langle M\rangle=-\Gamma\,\langle M\rangle,
\label{eq:qlt}
\end{equation}
at the~rate
\begin{equation}
\Gamma=\Re\!\int_0^\infty\!\dd\tau\,C(\tau)=\sum_K\frac{y_K\,\gamma_K\,B_K}{\Delta_K^2+\gamma_K^2}\equiv\sum_Ky_K\,\mathcal L_K .
\label{eq:golden}
\end{equation}
Each mode contributes
\begin{equation}
\int_0^\infty\dd\tau\,e^{-(\ii\Delta_K+\gamma_K)\tau}=\frac{1}{\gamma_K+\ii\Delta_K},
\end{equation}
whose real part is a Lorentzian in the detuning, of~width~$\gamma_K$.

Equation~\eqref{eq:qlt} is Bloch's longitudinal ($T_1$) relaxation of a parcel of spins under a fluctuating drive~\cite{Bloch:1946zza,Bloembergen:1948}. While the waves grow, $\Gamma\ge0$, so a parcel can only lose polarization. Fast waves continue to grow as long as the coarse-grained distribution has a crossing (Sec.~\ref{sec:band} and Ref.~\cite{Zaizen:2022cik}), so the relaxation continues until the crossing is gone. For slow instabilities, by contrast, a crossing does not suffice, as we showed with Mukherjee from the sign of the slope at the crossing~\cite{Dasgupta:2025quc}; see also Ref.~\cite{Fiorillo:2025kko}.

Equation~\eqref{eq:golden} is the kernel of Ref.~\cite{Fiorillo:2026byh}, with the same normalization: our~$y_K$ is their~$|\psi_{0,K}|^2$. There it is obtained from the linear response of each velocity to the unstable eigenmodes, which is our first-order step. Here it follows from single spins. In the quantum picture of plasma waves~\cite{Pines:1962}, applied to flavor waves in Ref.~\cite{Fiorillo:2025npi}, the same rate is the golden-rule rate of emission and absorption of flavor-wave quanta, once the energy-conserving delta function is broadened by the growth rate, as done in Ref.~\cite{Fiorillo:2026byh}.

To integrate Eq.~\eqref{eq:qlt} in time we also need the powers, which grow as~$\partial_ty_K=2\gamma_Ky_K$. The frequencies~$\Omega_K$ and growth rates~$\gamma_K$ come from the dispersion relation of the current~$\langle M\rangle$, with~$\omega_R=\Omega_R+\langle M_0\rangle$ and~$k=K+\langle M_1\rangle$. Together these equations are the quasi-linear theory of Ref.~\cite{Fiorillo:2026byh}. As remarked there, in a periodic box this costs about as much as solving Eq.~\eqref{eq:eom} directly, because the dispersion relation is solved at each time~step.

Each unstable mode conserves lepton number on its~own:
\begin{equation}
\int\dd v\,G\,B_K\,\frac{\gamma_K}{\Delta_K^2+\gamma_K^2}=0.
\label{eq:neutral}
\end{equation}
The reason is that the length of a spin is constant. With mode~$K$ alone, the first-order transverse part~$\mathfrak p=G\mathfrak h_K/(\omega-kv)$ has~$|\mathfrak p|^2=G^2y_KB_K/(\Delta_K^2+\gamma_K^2)$, and since~$M^2+|\mathfrak p|^2=G^2$, the lepton number is shortened~to
\begin{equation}
M\simeq G-\frac{y_K\,G\,B_K}{2\,(\Delta_K^2+\gamma_K^2)}.
\end{equation}
Total lepton number, $\int\dd v\,\langle M\rangle$, is conserved for any seed, also for a seed in mode~$K$ alone. So the last term integrates to zero over~$v$, and since~$y_K$ and~$\gamma_K$ do not depend on~$v$, this is Eq.~\eqref{eq:neutral}. The dispersion relation gives the same, since it makes~$\int\dd v\,GB_K/(\omega-kv)=1-|\Omega/K|^2$ real, and the imaginary part of this integral is minus the left-hand side of Eq.~\eqref{eq:neutral}. Each mode conserves lepton number separately; the proof of global conservation in Ref.~\cite{Fiorillo:2026byh} goes through mode by mode.

Equation~\eqref{eq:neutral} also fixes the growth rate of a weak instability, as a balance between emission at the resonance, where~$G<0$ for a mode with~$Q>0$ (Sec.~\ref{sec:band}), and absorption over the majority side. For~$\gamma\ll|k|$ the Lorentzian is narrow, and at fixed~$k$, with~$\Delta_K=k(v_r-v)$, we expand it~in~$\gamma$:
\begin{equation}
\frac{\gamma}{\Delta_K^2+\gamma^2}=\frac{\pi}{|k|}\,\delta(v-v_r)+\frac{\gamma}{k^2}\,\frac{1}{(v-v_r)^2}+\mathcal O(\gamma^2).
\label{eq:lorsplit}
\end{equation}
The first term is the limit~$\gamma\to0$, the narrow core at the resonance. The second is the tail~$\gamma/\Delta_K^2$ away from the resonance. Integrated over~$v$, the tail diverges at~$v=v_r$. This divergence cancels against the core of the Lorentzian, which holds slightly less than the weight~$\pi/|k|$ of the delta function. What is left is the so-called Hadamard finite part, the derivative of a principal~value:
\begin{equation}
\mathrm{f.p.}\!\int\dd v\,\frac{GB_K}{(v-u)^2}\equiv\partial_u\,\mathcal P\!\!\int\dd v\,\frac{GB_K}{v-u}.
\end{equation}
Equation~\eqref{eq:neutral} then reads
\begin{equation}
\frac{\pi G(v_r)B_K(v_r)}{|k|}+\frac{\gamma\,Q(v_r)}{k^2}=0 .
\end{equation}
The emission at the resonance does not depend on~$\gamma$, while the absorption in the tail is proportional to~$\gamma$, so the balance fixes the growth~rate,
\begin{equation}
\begin{gathered}
\gamma=-\frac{\pi|k|\,G(v_r)B_K(v_r)}{Q(v_r)},\\
Q(v_r)=\partial_u\,\mathcal P\!\!\int_{-1}^1\!\dd v\,\frac{G B_K}{v-u}\Big|_{u=v_r},
\end{gathered}
\label{eq:weak}
\end{equation}
with the derivative taken at~fixed~$B_K$.

To evaluate~$Q$ we shift~$v$ by~$u$, so that the pole no longer depends on~$u$, as in Ref.~\cite{Dasgupta:2025quc}. The derivative then acts only on~$GB_K$ and on the limits of the integral,~and
\begin{equation}
Q=\mathcal P\!\!\int_{-1}^1\!\dd v\,\frac{(GB_K)'}{v-v_r}-\frac{G(1)B_K(1)}{1-v_r}-\frac{G(-1)B_K(-1)}{1+v_r},
\end{equation}
with the prime a derivative in~$v$. The last two terms come from the ends of the velocity range, and they drop if~$G$ or~$B_K$ vanishes at~$v=\pm1$. Compared with exact roots of the dispersion relation, Eq.~\eqref{eq:weak} has a relative error of order~$\gamma/|k|$ except near~$K=0$, as does the inverse-Landau~rate.

\subsection{The window criterion}\label{sec:validity}

We now ask when a box provides the decorrelating drive that Eq.~\eqref{eq:golden} assumes. Two things can fail, and each gives one of the two inequalities of a window~criterion.

\emph{Overlap.} A neutrino that is resonant with a single box mode is driven by one wave, and its lepton number swings back and forth instead of relaxing, as in the pendulum. It relaxes only if several waves drive it at once, so that the sum over modes in Eq.~\eqref{eq:corr} acts like an integral, and for this the resonances of neighboring box modes must overlap. We define~$S$ as the range of resonant velocities~$v_r=\omega_R/k$, within~$[-1,1]$, of the modes that grow at more than half the maximal rate. We leave out the slower modes because on a weak branch that reaches~$k\to0$, $v_r$ ranges over all velocities while the power is small. Of order~$\NB$ modes share the range~$S$, so neighboring resonances lie roughly~$S/\NB$ apart. They overlap when the resonance width exceeds this spacing, $\gamma/|k|\gtrsim S/\NB$, with~$\gamma$ and~$k$ those of the fastest mode. This has the form of Chirikov's overlap criterion~\cite{Chirikov:1979zz}.

\emph{Phase mixing.} Overlap alone does not relax the resonant neutrinos. The neutrinos resonant with the fastest modes have different velocities, and they must be rotated at clearly different rates. Otherwise they turn together, as a beam does, and the minority side swings coherently. Their detunings from a given mode are spread over~$|k|S$, and neutrinos whose detunings differ by less than the broadening~$\gamma$ of the drive are rotated alike, so this needs~$|k|S\gtrsim\gamma$. Together,
\begin{equation}
\frac{S}{\NB}\lesssim\frac{\gamma}{|k|}\lesssim S .
\label{eq:window}
\end{equation}
We call the two inequalities the lower and the upper limit of the window criterion. In the ratios~$\gamma/|k|S$ and~$\NB\gamma/|k|S$ that we use below, they read~$\NB\gamma/|k|S\gtrsim1$ and~$\gamma/|k|S\lesssim1$.

The lower limit is a quantitative form of an earlier picture. B22 traced the settling of many-mode simulations to the dephasing and mixing of flavor waves of different wavenumbers~\cite{Bhattacharyya:2022eed}, and Liu et al.\ attributed their relaxation to intermode dephasing, likening it to overlapping resonances in a plasma~\cite{Liu:2025muc}. The upper limit is the condition for quasi-linear saturation rather than trapping, here a pendulum. In the flavor form of Ref.~\cite{Fiorillo:2026att} it reads~$\gamma\tau_{\rm corr}\lesssim1$, where~$\tau_{\rm corr}\sim1/(\delta k\,|v_r-v_{\rm gr}|)$ is the time a resonant neutrino takes to cross a wave packet of wavenumber spread~$\delta k$ and group velocity~$v_{\rm gr}=\dd\Omega_R/\dd K$. Such a packet spreads the resonant velocities over~$S\simeq\delta k\,|v_{\rm gr}-v_r|/|k|$, so~$\tau_{\rm corr}\sim1/|k|S$, and the two conditions~agree.

\begin{figure}[t]
\includegraphics[width=\columnwidth]{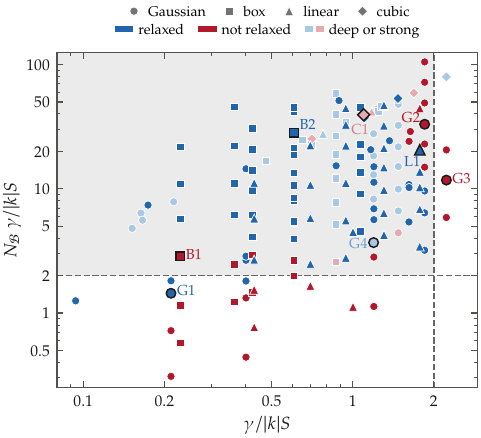}
\caption{All~$156$ simulations of our set in the plane of Eq.~\eqref{eq:window}. The marker gives the family of the distribution. Blue: relaxed, i.e., the time-averaged lepton number left on the minority side is below~$15\%$ of its initial value; red: not relaxed. Dark: a weak instability at a shallow crossing, within the assumptions of this paper; pale: a deep crossing ($I_-/I_+\ge0.2$) or a strong instability ($\gamma/|k|\ge1$), beyond them. Shaded: the region where the window criterion holds, with both constants set to~$2$. The eight labeled simulations are discussed in the text; simulations with other box lengths and the same distribution lie in the same column.}
\label{fig:window}
\end{figure}

\emph{The Markov condition.} The golden rule also assumes that the drive decorrelates, within a time~$\tau_c$, before it has rotated a spin appreciably, $|\mathbf h|\tau_c\ll1$. This is the Markov condition; in magnetic resonance it gives motional narrowing~\cite{Bloembergen:1948,Kubo:1954}. For saturated, overlapping modes the drive decorrelates as their detunings go out of phase, so~$\tau_c\sim1/\sigma_\Delta$, with~$\sigma_\Delta\simeq|k|S$ the spread of their detunings. The modes saturate when they relax the resonant neutrinos about as fast as they grow. With their power~$|\mathbf h|^2$ spread over detunings~$|k|S$, Eq.~\eqref{eq:golden} gives the rate~$\Gamma\sim|\mathbf h|^2/|k|S$, so at saturation~$|\mathbf h|^2\sim\gamma|k|S$, and the Kubo number
\begin{equation}
\Ku\equiv\frac{|\mathbf h|}{\sigma_\Delta},\qquad \Ku^2\sim\frac{\gamma}{|k|S},
\label{eq:Ku}
\end{equation}
is the parameter of the upper limit, so the Markov condition adds no third inequality to the window criterion. Yet simulations that satisfy the criterion relax up to~$\Ku$ of order one (Sec.~\ref{sec:numerics}), and there their agreement with quasi-linear theory is~empirical.

\emph{In nature.} Near a neutrinosphere a region holds~$\NB\gtrsim10^3$ modes (Sec.~\ref{sec:consequences}), so the lower limit is satisfied easily. Whether the region relaxes then depends on its distribution, through the upper limit, provided the waves grow before they leave the region, $L\gg|v_{\rm gr}|/\gamma$.

\subsection{Tests in simulations}\label{sec:numerics}

Simulations are consistent with both inequalities of Eq.~\eqref{eq:window}, with constants of about~$2$~(Fig.~\ref{fig:window}).

\emph{The simulations.} All our distributions have a single crossing (Tables~\ref{tab:dists} and~\ref{tab:dists2}, Appendix~\ref{app:dists}), and they come in four families. The Gaussian distributions (simulations G1--G7) are differences of two Gaussians: $G=e^{-(1-v)^2/2s^2}-a\,e^{-(1+v)^2/2\sigma^2}$, with a minority side that is flat ($\sigma\to\infty$) or narrow, and differences of two forward-peaked Gaussians, of the kind found near neutrino decoupling and used in Ref.~\cite{Yi:2019hrp}. The box-shaped distributions, B, are constant on each side of a crossing at~$v_c$, as in B20b. The piecewise-linear distributions, L, and the cubic ones, C, are as in B22. We have run~$156$ simulations of~$48$ distributions, and Fig.~\ref{fig:window} shows all of them. The distribution~$G$ sets~$\gamma/|k|S$, and the box length~$L$ sets~$\NB$. So a distribution simulated with several box lengths lies in one column of the figure and probes the lower limit, and changing the distribution moves the column and probes the upper one.

We run and judge every simulation by the same rule. Each simulation is run to~$t\gamma_{\max}=150$ (Appendix~\ref{app:num}). We judge it by its residual, i.e., the lepton number left on the minority side as a fraction of its initial value. The residual oscillates, the more so the fewer modes the box holds, so we average it over~$125<t\gamma_{\max}<150$ and over the realizations of the seed noise, and a simulation counts as relaxed if this average is below~$15\%$ in magnitude. We count as band modes all wavenumbers~$K=2\pi n/L$ of the box that lie inside the band, the uniform one~$n=0$ included. A box with one band mode holds a single wave (Sec.~\ref{sec:break}) and does not test the window criterion, so every simulation of the set has at least two.

We test the window criterion on the~$114$ simulations within our assumptions, i.e., those with a weak instability at a shallow crossing, drawn dark in Fig.~\ref{fig:window}. None of the~$5$ with~$\NB\gamma/|k|S<1$ relaxes, and all~$63$ with~$\NB\gamma/|k|S\ge3$ and~$\gamma/|k|S<1.5$ do. The other~$46$ lie near one of the two limits, and they fail differently at each. Near the lower limit, $14$ of the~$23$ simulations with~$1\le\NB\gamma/|k|S<3$ do not relax, and all of them are incomplete, i.e., still left with lepton number of the original sign. Near the upper limit, $12$ of the~$23$ simulations with~$\gamma/|k|S\ge1.5$ do not relax, and all of them are overturned, i.e., left with lepton number of the opposite sign. A simpler rule, four or more band modes with~$\gamma/|k|S<1.5$, separates the relaxed simulations from the others almost as well, so the simulations test the need for many modes more than the factor~$\gamma/|k|S$ in the lower~limit.

We now describe eight simulations of the set, labeled in Fig.~\ref{fig:window}. They lie near the two limits of the window criterion, well within it, or far outside our assumptions, and we use each to make one of the following points. For most of them the distribution was also simulated with other box lengths~$L$, along the column of the labeled simulation, and we give these results~too.

\emph{Well below the lower limit nothing relaxes.} With the distribution of G1, the two simulations in shorter boxes, and with that of B1 the one in the shortest box, all at~$\NB\gamma/|k|S<1$, are left with~$20$ to~$70\%$ of their minority lepton number.

\emph{Near the lower limit the onset depends on the distribution,} perhaps because how far two resonances must overlap depends on their shapes. G1, whose distribution is a Gaussian with a flat minority side, relaxes at~$\NB\gamma/|k|S=1.4$, close to the limit. B1, whose distribution is box-shaped, does not relax at~$2.9$, although the criterion holds there. With this distribution the simulations in longer boxes, from~$\NB\gamma/|k|S\approx6$ on, all~relax.

\emph{Well within the window criterion every weak instability relaxes.} B2, at~$\NB\gamma/|k|S=28$, relaxes. Its distribution was also simulated with~$13$ other box lengths, to probe the lower limit. All~$12$ simulations with~$\NB\gamma/|k|S$ from~$4$ to~$45$ relax, B2 among them, and only the two in the shortest boxes, close to the lower limit, do~not.

\emph{Toward the upper limit the minority side turns as a whole.} In short boxes it swings, and in long ones it is overturned. G2, at~$\gamma/|k|S\approx1.85$, is overturned by about~$20\%$, and its distribution, simulated with nine box lengths, shows both. In the two shortest boxes the residual is small only because the whole minority side swings through zero, by about half of its lepton number, as a beam would. In the six longest, G2 among them, the minority side is overturned by about~$20\%$. L1, at~$\gamma/|k|S\approx1.8$, relaxes. Of the five other simulations of its distribution, the four in shorter boxes relax, and the one in the longer box is overturned by about~$20\%$. Beyond the upper limit, at~$\gamma/|k|S\approx2.2$, G3 is overturned by about~$40\%$, and none of the three simulations of its distribution relaxes; they are overturned by~$20$ to~$40\%$. Many of these simulations still drift slowly toward zero, so these outcomes hold for the times we follow, not for~$t\to\infty$; Ref.~\cite{Fiorillo:2026byh} expects a coherent stage dominated by a single mode to be transient.

\emph{Simulations relax even where the Markov condition is marginal.} By Eq.~\eqref{eq:Ku}, $\Ku^2\sim\gamma/|k|S$, which is about~$1.8$ for L1, and yet L1 relaxes, its minority side overturned by about~$9\%$. The cost seems to be accuracy. In the first swing the spins of the minority side turn together and overshoot, and most relaxed simulations end slightly overturned, perhaps retaining part of this overshoot: of the~$83$ relaxed simulations within our assumptions, $65$ end with the minority side slightly overturned, nearly all of them by less than~$10\%$ of its initial lepton number.

\emph{Beyond our assumptions the simulations can still relax.} A strong instability lies beyond the assumptions of the window criterion, and a deep crossing beyond those of the closed form (Sec.~\ref{sec:approx}), so we draw such simulations pale. G4, a strong instability at a deep crossing, relaxes, although its box holds only three band modes. With its distribution the simulations in all seven longer boxes relax too. C1, a strong instability at a shallow crossing, satisfies the window criterion but is left overturned by about~$25\%$. Of the~$42$ simulations beyond our assumptions~$36$ relax. Of the six that do not, four are strongly unstable and overturned by about~$20$ to~$25\%$ although they satisfy the criterion, C1 among them, and in two the box holds only three band modes.

\section{The Depolarization Profile}\label{sec:profile}

\begin{figure}[t]
\includegraphics[width=\columnwidth]{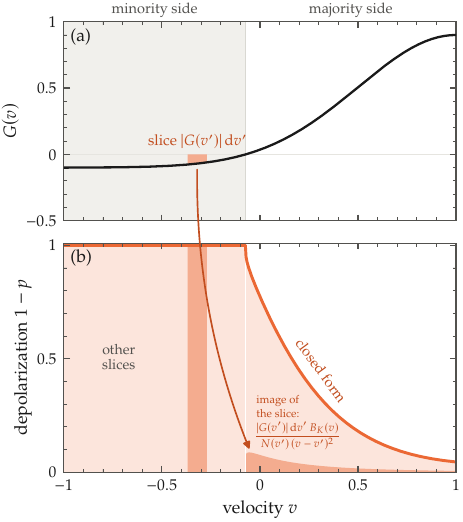}
\caption{One minority slice and its image on the majority side, from the closed form, Eqs.~\eqref{eq:kres} and~\eqref{eq:closed}, for~$G=e^{-2(1-v)^2}-0.1$. (a) Initial distribution, with a velocity slice. (b) Depolarization~$1-p$. Each minority-side slice is emptied ($1-p=1$) and leaves an image, its share of~$1-p$ on the majority side; the images of all slices add up to~$1-p$. The slice of (a) and its image are in the darker tint.}
\label{fig:profile}
\end{figure}

In this section we derive the end state in a box that satisfies the window criterion, for a weak instability, $\gamma\ll|k|$, at a shallow crossing: the fraction~$p$ of lepton number left at each velocity, from the initial distribution~$G$ alone. Both assumptions matter. For a deep crossing or a strong instability we do not expect the result to hold, and any agreement with the simulations there (Sec.~\ref{sec:deep}) raises a question to be understood rather than confirming a prediction. Within the assumptions, the minority side depolarizes fully, and the majority side loses the same amount of lepton number, mostly near the crossing (Fig.~\ref{fig:profile}). First, lepton-number conservation fixes how much the majority side loses (Sec.~\ref{sec:identity}). Second, the saturated waves tilt the majority neutrinos, and the tilts set where it loses (Sec.~\ref{sec:endstate}). Third, we find from~$G$ the mode resonant at each minority velocity (Sec.~\ref{sec:resmode}). Fourth, each mode conserves lepton number on its own, which fixes its power and gives the closed form (Sec.~\ref{sec:closedform}).

\subsection{How much the majority side loses}\label{sec:identity}

The relaxation stops only when the minority side is fully depolarized, i.e., $p=0$ there. The unstable waves continue to grow as long as the coarse-grained distribution has a crossing, and while they grow a parcel can only lose lepton number (Sec.~\ref{sec:golden}). B20b found this end state in simulations of the piecewise-constant distribution~\cite{Bhattacharyya:2020jpj}. Zaizen and Nagakura identified it from the stability of the averaged distribution~\cite{Zaizen:2022cik}. The minority side thus loses all of its lepton number, $I_-$. Since the total lepton number is conserved, the majority side loses the same~amount,
\begin{equation}
\int_{G>0}\dd v\,G\,(1-p)=I_-,
\label{eq:identity}
\end{equation}
as in B20b and in the prescriptions of Refs.~\cite{Zaizen:2022cik,Xiong:2023vcm}.

Equation~\eqref{eq:identity} fixes how much the majority side loses, but not at which velocities. Fiorillo and Raffelt computed the profile numerically and gave the mechanism~\cite{Fiorillo:2026byh}. Each mode saturates by depolarizing the minority neutrinos at its resonance, on a logistic curve at its initial growth rate, and it ends with a power fixed by the lepton number initially there. The majority side loses lepton number by absorbing the waves off resonance, through the tail of the Lorentzian of Eq.~\eqref{eq:golden}. Our contribution here is a closed form for the profile that quasi-linear theory predicts, which follows from the initial distribution~alone.

\subsection{The tilt}\label{sec:endstate}

Away from the crossing a majority neutrino is resonant with no mode, and the waves only tilt it. A single wave, as it grows, adiabatically tilts it by the angle~$\theta\simeq|\mathbf h_K|/|\Delta_K|$ [Sec.~\ref{sec:onemode}, Fig.~\ref{fig:spins}(c)], and a neutrino tilted by~$\theta$ is left with the fraction~$\cos\theta\simeq1-\theta^2/2$ of its lepton number. With many waves, each tilts the neutrino by its own angle, and averaged over the parcel the squares of these angles add, for any phases of the waves. With~$|\mathbf h_K|^2=y_KB_K$, a neutrino on the majority side therefore depolarizes~by
\begin{equation}
1-p\simeq\sum_{K}\frac{y_K\,B_K}{2\,\Delta_K^2},
\label{eq:tilt}
\end{equation}
with~$y_K$ the final power of~mode~$K$.

The squares add for the same reason as in Sec.~\ref{sec:golden}. For~$|\Delta_K|\gg|\mathbf h|,\gamma_K$ the transverse part of the spin follows the waves, $\mathfrak p\simeq G\sum_K\mathfrak h_K/\Delta_K$, with~$\mathfrak h_K$ the term of mode~$K$ in~$\mathfrak h$, as for one wave in Ref.~\cite{Fiorillo:2026att}. Since the length of a spin is constant, $M\simeq G-|\mathfrak p|^2/2G$. In~$|\mathfrak p|^2$ the cross terms of two modes contain the factor~$e^{\ii(k-k')x_0}$ and vanish in the parcel average, which leaves Eq.~\eqref{eq:tilt}, to second order in the tilts and with the powers at that instant. This needs~$\sum_K|\mathbf h_K|/|\Delta_K|\ll1$, which holds away from the~crossing.

The same result follows from quasi-linear theory. We integrate Eq.~\eqref{eq:qlt} in time at fixed~$v$ to~get
\begin{equation}
p=\exp\Big(-\sum_K\Phi_K\Big),\qquad \Phi_K=\int_0^\infty\!\dd t\,y_K\,\mathcal L_K .
\label{eq:pS}
\end{equation}
Far from every resonance, $|\Delta_K|\gg\gamma_K$, the Lorentzian of Eq.~\eqref{eq:golden} is~$\mathcal L_K\simeq\gamma_KB_K/\Delta_K^2$. Since the power grows as~$\partial_ty_K=2\gamma_Ky_K$, the integrand of~$\Phi_K$ is~$(B_K/2\Delta_K^2)\,\partial_ty_K$, i.e., a total derivative. Holding~$\Delta_K$ and~$B_K$ at their initial values (Sec.~\ref{sec:approx}), we~obtain
\begin{equation}
\Phi_K\simeq\frac{B_K}{2\Delta_K^2}\big(y_K^{\rm fin}-y_K^{\rm ini}\big)\simeq\frac{y_K\,B_K}{2\Delta_K^2},
\label{eq:SKfar}
\end{equation}
since the seed power is negligible. How~$\gamma_K$ falls during the saturation drops out. For a shallow crossing~$\sum_K\Phi_K\ll1$ on the majority side, so~$1-p\simeq\sum_K\Phi_K$, which is~Eq.~\eqref{eq:tilt}.

Near a resonance, $|\Delta_K|\lesssim\gamma_K$, the time integral in Eq.~\eqref{eq:pS} depends on how the growth rate falls. We take the logistic curve of Ref.~\cite{Fiorillo:2026byh}, on which the power rises from~$y_K^{\rm ini}$ to~$y_K^{\rm fin}$ at the initial growth rate~$\gamma_K^{\rm ini}$, and the growth rate falls linearly with the power. Then~$y\,\dd t=\dd y/2\gamma$ and~$\dd y=-(y_K/\gamma_K^{\rm ini})\,\dd\gamma$, with~$y_K\simeq y_K^{\rm fin}-y_K^{\rm ini}$. Again holding the detuning fixed, we~find
\begin{equation}
\begin{split}
\Phi_K&=\frac{B_K\,y_K}{2\gamma_K^{\rm ini}}\int_0^{\gamma_K^{\rm ini}}\frac{\dd\gamma}{\Delta_K^2+\gamma^2}\\
&=\frac{B_K\,y_K}{2\gamma_K^{\rm ini}|\Delta_K|}\arctan\frac{\gamma_K^{\rm ini}}{|\Delta_K|}.
\end{split}
\label{eq:arctan}
\end{equation}
For~$|\Delta_K|\gg\gamma_K^{\rm ini}$ this is Eq.~\eqref{eq:SKfar} again. For~$|\Delta_K|\ll\gamma_K^{\rm ini}$ it has a~$1/|\Delta_K|$ core, sharper than any single Lorentzian, because late in the saturation the power is largest and the Lorentzian~narrowest.

On the majority side, more than a resonance width from the crossing, the loss is therefore not relaxation but a coherent tilt by the waves that remain. It would reverse itself if the waves went away adiabatically. In a collisionless box they stay, and so the lepton number of the parcel stays reduced. The same point is noted for quasi-linear theory in Ref.~\cite{Fiorillo:2026byh}, since the waves are collective excitations of the non-resonant~neutrinos. Only the loss on the minority side, within a resonance width of the resonant velocity of each mode, is~irreversible.

\subsection{The mode resonant at each velocity}\label{sec:resmode}

For a weak instability the resonances are narrow, and a mode with~$Q>0$ grows only if it is resonant on the minority side (Sec.~\ref{sec:band}). We take each minority velocity~$v'$ to be resonant with one band mode, the one whose phase velocity~$\omega_R/k$ equals~$v'$, as in the resonant limit of Ref.~\cite{Fiorillo:2026byh}. From here on we label the modes by~$v'$ instead of~$K$. To find the mode resonant at~$v'$, we set~$\omega=kv'$ in the dispersion relation, i.e., we neglect~$\gamma$ against~$|k|$, and solve~for~$k$.

At the real frequency~$\omega=kv'$ the integrals~$I_n$ of Sec.~\ref{sec:band} have a pole at~$v=v'$. The Landau prescription, $\omega\to kv'+\ii0$, regulates it~as
\begin{equation}
\frac{1}{\omega-kv}=\frac1k\,\mathcal P\frac{1}{v'-v}-\frac{\ii\pi}{|k|}\,\delta(v-v') ,
\label{eq:landau}
\end{equation}
so each integral is a principal value plus the contribution of the neutrinos~at~$v'$,
\begin{equation}
I_n=\frac{J_n}{k}-\frac{\ii\pi}{|k|}\,v'^{\,n}G(v'),\quad J_n(v')=\mathcal P\!\!\int\!\dd v\,\frac{v^nG}{v'-v}.
\label{eq:In}
\end{equation}
The~$J_n$ are the Hilbert transforms of~$v^nG$, and only~$J_0$ needs to be computed. Writing~$v/(v'-v)=v'/(v'-v)-1$, we find the recursion~relations
\begin{equation}
J_1=v'J_0-G_0,\qquad J_2=v'J_1-G_1 .
\label{eq:Jrel}
\end{equation}

It is convenient to write the dispersion relation in a form linear in the~$I_n$. We divide Eq.~\eqref{eq:disp} by~$\omega-kv$ and integrate over~$v$, with~$\mathfrak p_1=(\Omega/K)\mathfrak p_0$ from the continuity equation (Sec.~\ref{sec:golden}). This gives the dispersion relation as~$D=0$, with the dielectric~function
\begin{equation}
D=1-I_0+I_1\,\frac{\Omega}{K},
\label{eq:eps}
\end{equation}
which is the form~$(I_0-1)(I_2+1)-I_1^2$ of Sec.~\ref{sec:band} multiplied by~$-k/K$. At~$\omega_R=kv'$ the real part of~$D$ must~vanish,
\begin{equation}
1-\frac{J_0}{k}+\frac{J_1}{k}\,\frac{\Omega}{K}=0,\qquad \Omega=kv'-G_0,\quad K=k-G_1 .
\label{eq:Reeps}
\end{equation}
This is a quadratic equation for~$k$. We multiply it by~$kK$ and collect powers of~$k$ to~get
\begin{equation}
k^2-\big(G_1+J_0-v'J_1\big)\,k+\big(J_0G_1-J_1G_0\big)=0 .
\label{eq:quadraw}
\end{equation}
By Eq.~\eqref{eq:Jrel} the linear coefficient is~$J_0-J_2$ and the constant is~$J_1^2-J_0J_2$, so the two roots~are
\begin{equation}
k=\tfrac12\Big[J_0-J_2\pm\sqrt{(J_0+J_2)^2-4J_1^2}\Big].
\label{eq:kres}
\end{equation}
The same quadratic, in~$\omega$ rather than~$k$, gives the~$k=0$ mode in Ref.~\cite{Dasgupta:2018ulw}. At a finite phase velocity, with principal values, it is in Ref.~\cite{Yi:2019hrp}, and it gives the two branches of weakly unstable modes of Ref.~\cite{Fiorillo:2024uki}. Our new contribution here is the choice of one root at each minority velocity, the treatment of a negative discriminant described below, and the use of both for the end~state.

The imaginary part of~$D$ gives the growth rate. For small~$\gamma$ we expand~$D(\Omega_R+\ii\gamma)\simeq D(\Omega_R)+\ii\gamma\,\partial_\Omega\Re D$, and setting the imaginary part to zero gives the inverse-Landau growth rate~\cite{Fiorillo:2024uki},
\begin{equation}
\gamma=-\frac{\Im D}{\partial_\Omega\Re D}.
\label{eq:gammaIL}
\end{equation}
By Eq.~\eqref{eq:In}, $\Im D=\pi G(v')(1-v'\Omega/K)/|k|$. At fixed~$K$, $\Re I_n=J_n(\omega/k)/k$, so~$\partial_\Omega\Re I_n=J_n'/k^2$ with~$J_n'=\dd J_n/\dd v'$,~and
\begin{equation}
\partial_\Omega\Re D=\frac{-J_0'+J_1'\,\Omega/K}{k^2}+\frac{J_1}{kK} .
\label{eq:dReeps}
\end{equation}

Of the two roots of Eq.~\eqref{eq:kres} we take the one of larger~$|k|$. We chose this rule with the simulations of Sec.~\ref{sec:compare} in view, but it is consistent with the exact modes. In the deep crossings, where the two roots differ most, the exact mode at the wavenumber of this root grows and is resonant near~$v'$, whereas at that of the other root it grows much more~slowly.

Near the edge of the minority side the discriminant of Eq.~\eqref{eq:kres} can be negative, so that there is no real root. There we truncate the discriminant at zero, i.e., we take the double root~$k=(J_0-J_2)/2$, at which the two roots merge, and assign to those slices the form factor of this mode. Slices whose roots are both stable are~dropped.

\subsection{The closed form}\label{sec:closedform}

It remains to find the power of each mode. We obtain it from two properties of the mode, without following its growth in time. First, the mode resonant at~$v'$ tilts the majority side by Eq.~\eqref{eq:tilt}, with the detuning~$\Delta_K=\omega_R-kv=k(v'-v)$. Second, it conserves lepton number on its own, Eq.~\eqref{eq:neutral}. So the lepton number that it removes at its resonance must equal what its tilt takes from the majority side. Consider the modes resonant within~$\dd v'$ of~$v'$, with total power~$y_K$. They empty the minority slice~$|G(v')|\,\dd v'$, and the balance~reads
\begin{equation}
\begin{aligned}|G(v')|\,\dd v'&=\frac{y_K}{2k^2}\int_{G(u)>0}\!\dd u\,G(u)\,\frac{B_K(u)}{(u-v')^2}\\&=\frac{y_K}{2k^2}\,N(v').\end{aligned}
\label{eq:budget}
\end{equation}
We neglect the off-resonant minority neutrinos. Per mode they are not small, but since the whole minority side is emptied they only shift weight between the images of different slices; for the~$a=0.05$ distribution of Fig.~\ref{fig:closed} this changes~$p$ by about~$1\%$ (rms). Here~$N(v')$ is the lepton number that the majority side loses per unit~$y_K/2k^2$. Equation~\eqref{eq:budget} fixes the power, $y_K/2k^2=|G(v')|\,\dd v'/N(v')$. The factor~$k^2$ cancels, so the mode enters only through its form factor. We insert this power into Eq.~\eqref{eq:tilt}, with~$\Delta_K^2=k^2(v-v')^2$, and sum over the modes, i.e., integrate over~$v'$, to~get
\begin{equation}
\begin{gathered}
1-p=\int_{G(v')<0}\!\dd v'\,\frac{|G(v')|}{N(v')}\,\frac{B_K}{(v-v')^2},\\
N(v')=\int_{G(u)>0}\!\dd u\,G(u)\,\frac{B_K(u)}{(u-v')^2},
\end{gathered}
\label{eq:closed}
\end{equation}
where~$K$ is the mode resonant at~$v'$. Its form factor~$B_K=|1-\Omega v/K|^2$ has~$\Omega=kv'-G_0$ and~$K=k-G_1$, with~$k$ from~Eq.~\eqref{eq:kres}.

Each minority slice thus leaves an image of shape~$B_K/(v-v')^2$ on the majority side, and~$1-p$ there is the sum of these images [Fig.~\ref{fig:profile}(b)]. The majority side loses the lepton number of each slice in proportion to~$G(v)B_K/(v-v')^2$, and~$N(v')$, the sum of these weights, normalizes them so that the slice is removed exactly once. A mode resonant near the crossing strongly tilts many majority neutrinos, and so saturates at low power. The closed form assumes a single crossing, a weak instability that satisfies the window criterion, Eq.~\eqref{eq:window}, and the longitudinal field and modes of the initial distribution, which hold only for a shallow crossing (Sec.~\ref{sec:approx}). A deep crossing or a strong instability lies beyond these assumptions, and there we do not expect Eq.~\eqref{eq:closed} to hold as~such.

Equation~\eqref{eq:closed} satisfies Eq.~\eqref{eq:identity} by construction, at the order of Eq.~\eqref{eq:tilt}. If we multiply it by~$G$ and integrate over the majority side, the factor~$B_K/(v-v')^2$ turns into~$N(v')$, which cancels, and what is left is~$\int_{G<0}\dd v'\,|G(v')|=I_-$. Where the depolarization is not small we use~$p=e^{-c\,\Phi}$, with~$\Phi$ the right side of Eq.~\eqref{eq:closed} and~$c$ fixed by Eq.~\eqref{eq:identity}, which retains the shape and restores exact~conservation.

In practice the closed form needs from the initial~$G$ only its moments~$G_0$ and~$G_1$ and the principal value~$J_0(v')$, and the derivative of~$J_0$, which determines whether a root grows. It needs no solution of the full dispersion relation, only the two rules of Sec.~\ref{sec:resmode}: the choice of root, and the truncation of the discriminant where it is~negative.

The form factor~$B_K$ is where the dispersion relation enters, and it matters. With~$B_K=1$ the profile is too weak at the crossing and too strong far from it, and its rms deviation from the simulation is about seven times larger. The width of the resonances, by contrast, hardly matters. Replacing the inverse square by the full time-integrated kernel, Eq.~\eqref{eq:arctan}, changes~$p$ by at~most a few~percent.

A simple limit shows the shape of the profile. To see the shape alone, we drop the form factor, $B_K=1$, at the cost in accuracy noted above. For a shallow crossing the minority side is narrow, so we retain only the first term of the Taylor expansion of~$G$ about the crossing, i.e., we take~$G$ linear on both sides of it. The image of each slice falls as the inverse square of the distance from it, so we may extend it over the whole majority side, and~$N(v')$, which varies only logarithmically, may be replaced by a constant. The integral over~$v'$ can then be easily done, and we~find
\begin{equation}
1-p=A\,g\Big(\frac{v-v_c}{\ell}\Big),\qquad g(\xi)=\ln\frac{1+\xi}{\xi}-\frac{1}{1+\xi},
\end{equation}
with~$\ell$ the extent of the minority side and~$A$ fixed by Eq.~\eqref{eq:identity}. This~$g$ rises logarithmically toward the crossing and falls as the inverse square far from~it.

The closed form also shows why the uniform rule, the zeroth order of B20b and the rule of Ref.~\cite{Zaizen:2022cik}, misestimates the velocity moments. Each minority neutrino at~$v'$ is in effect exchanged for a majority neutrino at the mean velocity of its image, near the crossing. The uniform rule spreads the loss evenly over the majority side instead, so it overestimates the change of the lepton-number flux, and it misses the change of the second moment when the crossing is~near~$v\approx0$.

In a variant of our method, which is no longer a closed form but still uses only the distribution~$G$, we take the modes from the end state instead of the initial one. To do so, we replace~$G$ by~$Gp$ in~$G_1$ and in the~$J_n$ of Eq.~\eqref{eq:kres} ($G_0$ is conserved), retain the weights~$|G(v')|/N(v')$, and iterate~$p$ to a fixed point. On the emptied minority side~$Gp=0$, so for~$v'$ there the~$J_n$ are integrals of~$v^n$ against the weight~$Gp/(v'-v)$, which has one sign. Then~$J_0J_2\ge J_1^2$ by the Cauchy--Schwarz~inequality. The discriminant of Eq.~\eqref{eq:kres} is then at least~$(J_0-J_2)^2$, so both roots are real at every minority velocity and no truncation is~needed.

\subsection{Comparison with simulations}\label{sec:compare}

\begin{figure*}[t]
\begin{minipage}[t]{\columnwidth}
\includegraphics[width=\columnwidth]{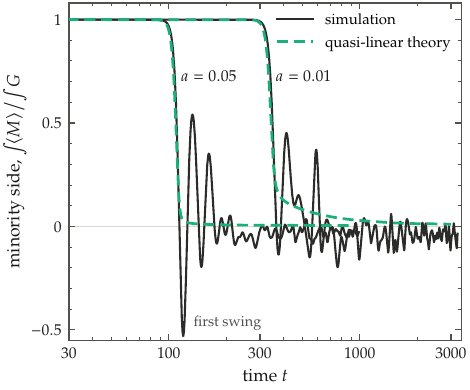}
\caption{One collective swing, then relaxation. Lepton number left on the minority side in simulations of~$G=e^{-2(1-v)^2}-a$, from the family of Ref.~\cite{Fiorillo:2026byh}, with~$a=0.05$ and~$L=400$ (59 band modes) and with~$a=0.01$ and~$L=600$ (37 band modes), one noise realization each, against the quasi-linear theory of Ref.~\cite{Fiorillo:2026byh} integrated from the same initial state (dashed), each to~$t\gamma_{\max}=150$. The time axis is logarithmic. The theory misses the swing and the oscillations that follow.}
\label{fig:relax}
\end{minipage}\hfill
\begin{minipage}[t]{\columnwidth}
\includegraphics[width=\columnwidth]{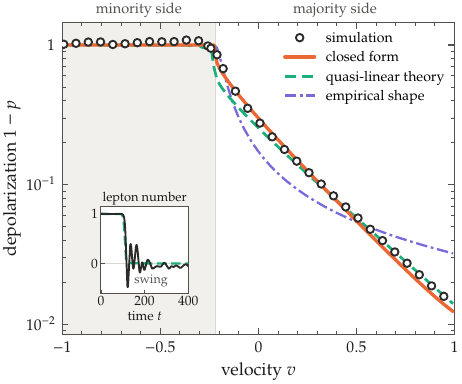}
\caption{End state of the~$a=0.05$ distribution of Fig.~\ref{fig:relax}, in a separate simulation on~$128$ velocity bins (Appendix~\ref{app:num}): $1-p$ for the simulation, the closed form of Eqs.~\eqref{eq:kres} and~\eqref{eq:closed}, exponentiated (Sec.~\ref{sec:closedform}), integrated quasi-linear theory, and the empirical shape~$(1+x^2)^{-1/2}$ of Ref.~\cite{Xiong:2023vcm} with its width fixed by Eq.~\eqref{eq:identity}. The minority side is shaded. Inset: minority lepton number, relative to its initial value, in the simulation (solid) and in quasi-linear theory (dashed).}
\label{fig:closed}
\end{minipage}
\end{figure*}

Quasi-linear theory integrated in time reproduces the relaxation of both simulations of Fig.~\ref{fig:relax}, apart from the first swing. Figure~\ref{fig:closed} shows the end state of a separate simulation of the~$a=0.05$ distribution, which does not change when the grid and the time step are refined (Appendix~\ref{app:num}). For the~$a=0.05$ simulation of Fig.~\ref{fig:relax}, averaged over~$125<t\gamma_{\max}<150$, the closed form does as well as integrated quasi-linear theory. Its rms deviation in~$p$ on the majority side is about~$1\%$, against about~$1$--$2\%$ for quasi-linear theory, $3\%$ for the empirical shape and~$6$--$7\%$ for the uniform rule of Ref.~\cite{Zaizen:2022cik}. The minority side is emptied to within a few percent of its initial lepton number. Far from the crossing the simulated profile falls off roughly as the inverse square of the distance from the crossing, as the tilt of Eq.~\eqref{eq:tilt}~does.

\begin{figure*}[t]
\centering
\includegraphics[width=\textwidth]{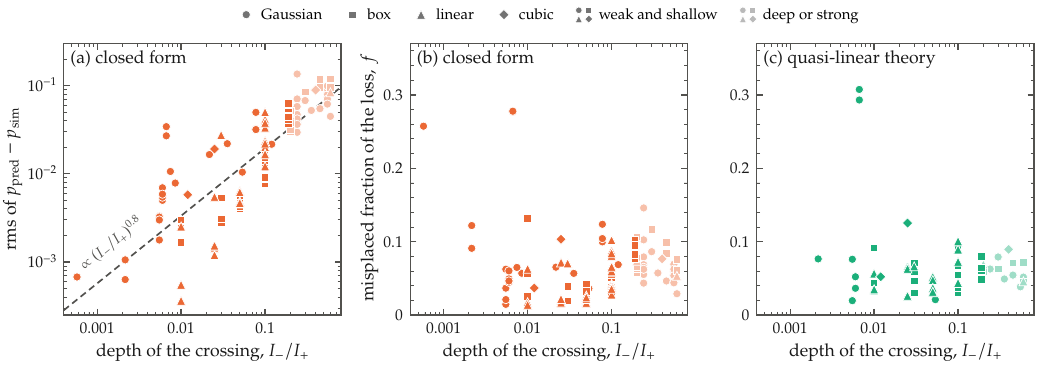}
\caption{Accuracy of the predicted end state against the depth of the crossing, for the~$119$ relaxed simulations of our set. The marker gives the family of the distribution, as in Fig.~\ref{fig:window}. Dark: weak instabilities at shallow crossings, within our assumptions; pale: deep crossings or strong instabilities, beyond them. (a) The $G$-weighted rms deviation in~$p$ of the closed form, Eq.~\eqref{eq:closed}, from the simulation, with a power law to guide the eye. (b) The fraction~$f$ of the majority side's loss that the closed form puts at the wrong velocities, Eq.~\eqref{eq:f}. (c) The same for quasi-linear theory integrated in time, in the~$62$ simulations where we integrated it.}
\label{fig:p1}
\end{figure*}

To see that this agreement is not special to one simulation, we use every relaxed simulation of the set of Sec.~\ref{sec:numerics}, $119$ in all (Fig.~\ref{fig:p1}). For each simulation we average the profile over~$125<t\gamma_{\max}<150$, the time interval in which we judge it, and compare it with the prediction on the majority~side.

We use two measures of agreement: the~$G$-weighted rms of~$p_{\rm pred}-p_{\rm sim}$, and the fraction of the majority side's loss that the prediction puts at the wrong~velocities,
\begin{equation}
f=\frac{\tfrac12\int_{G>0}\dd v\,G\,|p_{\rm pred}-p_{\rm sim}|}{\int_{G>0}\dd v\,G\,(1-p_{\rm sim})}\,.
\label{eq:f}
\end{equation}
Unlike the rms deviation, $f$ is not small merely because the loss is small: since the majority side loses~$I_-$, the~$G$-weighted mean of~$|p_{\rm pred}-p_{\rm sim}|$ on the majority side~is~$2f\,I_-/I_+$.

\emph{Within our assumptions} we have~$83$ relaxed simulations, all weakly unstable with shallow crossings. In them the closed form agrees with the simulation to better than~$1\%$ (rms) in~$p$ in the median, and to about~$6\%$ at worst; the deviation grows with the depth of the crossing [Fig.~\ref{fig:p1}(a)]. The closed form puts, in the median, about~$4\%$ of the majority side's loss at the wrong velocities [Fig.~\ref{fig:p1}(b)], and integrated quasi-linear theory about~$5\%$, in the~$46$ of these simulations for which we have it [Fig.~\ref{fig:p1}(c)]. Three simulations have~$f>0.25$. Their minority side holds less than~$1\%$ of the lepton number, so that~$f$ is a ratio of two small numbers, and their rms deviation is at most a few percent. Two of them lie near the upper limit of the window criterion, where quasi-linear theory does no~better.

\emph{Beyond our assumptions,} i.e., for the~$36$ relaxed simulations with deep crossings or strong instabilities, the closed form is still typically within~$5$--$10\%$. Its rms deviation is about~$6\%$ in the median and reaches about~$14\%$ in G4, whose box holds three band modes. Within this group, unlike the rms, $f$ does not grow with depth; its median here is about~$6$--$7\%$, as for quasi-linear theory. We look at six of these simulations in Sec.~\ref{sec:deep}.

\emph{Empirical shapes.} Over the~$83$ relaxed simulations with a weak instability at a shallow crossing, the median rms deviation from the simulation is about~$5\%$ for the uniform rule of Ref.~\cite{Zaizen:2022cik} and for~$(1+x^2)^{-1}$, and about~$3\%$ for~$(1+x^2)^{-1/2}$, both shapes of Ref.~\cite{Xiong:2023vcm}, and below~$1\%$ for Eq.~\eqref{eq:closed}, which is the closest of the four in~$67$ of these simulations. Over the~$22$ simulations of Gaussian distributions alone the shapes do better, with medians of about~$1$ to~$3\%$, and the closed form stays below~$1\%$.

The closed form approximates quasi-linear theory: compared directly with each other, along two families of Gaussians of fixed widths, the two differ by~$f$ of about~$3\%$ at the shallowest crossings and of up to about~$8\%$ at deeper ones. Where the closed form is closer to the simulation than quasi-linear theory is, the errors of the two partly cancel, so part of its lead over the empirical shapes is~fortunate. Unlike them, however, it is derived from the initial distribution alone, with no shape chosen and no parameter fitted, so it is a prediction rather than a fit.

\subsection{Deep crossings}\label{sec:deep}

\begin{figure*}[t]
\includegraphics[width=\textwidth]{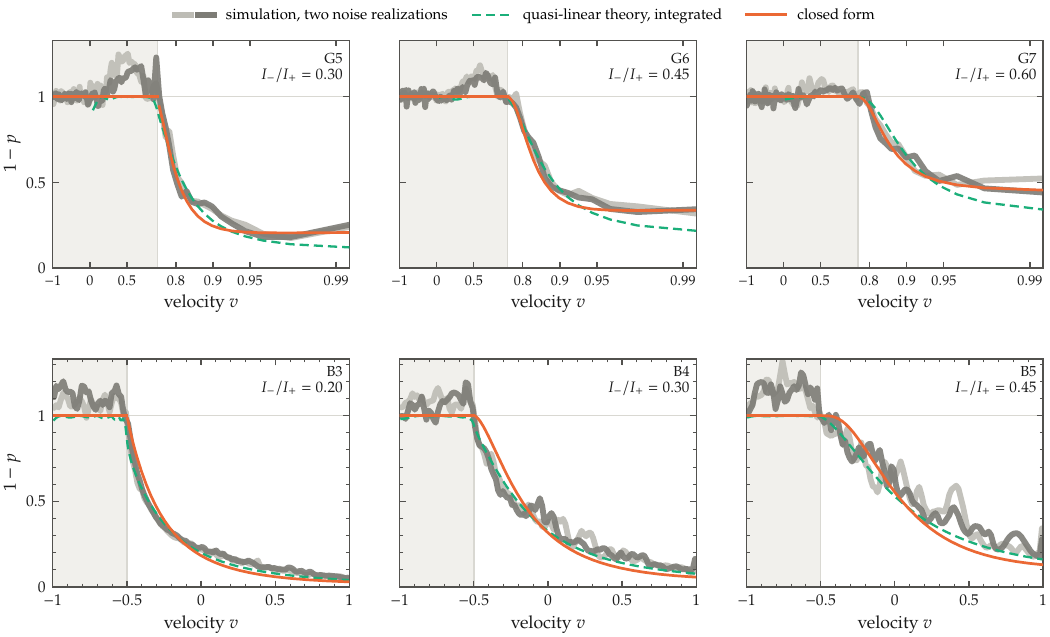}
\caption{End states of six deep crossings with weak instabilities, beyond the assumptions of the closed form, as depolarization~$1-p$: the Gaussians of fixed widths G5--G7 at~$I_-/I_+=0.3$, $0.45$ and~$0.6$ (top; their majority side lies at~$v>0.7$, and the velocity axis is logarithmic in~$1-v$), and the box-shaped distributions B3--B5, with the crossing at~$v_c=-0.5$, at~$I_-/I_+=0.2$, $0.3$ and~$0.45$ (bottom). Simulation, two noise realizations (light and dark gray), each averaged over~$125<t\gamma_{\max}<150$; quasi-linear theory integrated in time (dashed); the closed form, Eq.~\eqref{eq:closed} (solid). The minority side is shaded.}
\label{fig:deep}
\end{figure*}

We derived the closed form for a shallow crossing, and for a deep crossing we do not expect it to hold, since the longitudinal field and the modes then change during the relaxation (Sec.~\ref{sec:approx}). Yet for a weak instability,~$\gamma/|k|<1$, the closed form comes typically within~$5$--$10\%$ of the simulations of deep crossings, about as close as integrated quasi-linear theory (Fig.~\ref{fig:deep}). This agreement raises the question of why it holds, which we examine in this~section.

Figure~\ref{fig:deep} shows six such simulations, each with two noise realizations. For the Gaussians G5--G7 the closed form misses the simulation by an rms of~$5$ to~$7\%$ in~$p$, and it puts up to about~$10\%$ of the majority side's loss at the wrong velocities, as does integrated quasi-linear theory. For the box-shaped distributions B3--B5 it misses by about~$5$ to~$12\%$, with~$f$ of about~$10\%$, against about~$6\%$ for quasi-linear theory. The two noise realizations of one simulation differ from each other by about half as much as these misses, or more. These simulations are not fully settled, since between the time windows~$100<t\gamma_{\max}<125$ and~$125<t\gamma_{\max}<150$ their profiles still change by a few percent, but run on to~$t\gamma_{\max}=300$ their~$f$ changes by at most a few percent in absolute~terms.

\emph{The root.} For the Gaussians this agreement depends on the root of Eq.~\eqref{eq:kres}. With the other root, which grows much more slowly (Sec.~\ref{sec:resmode}), the closed form misses G5--G7 by an rms of about~$13$ to~$20\%$. Such a miss is a wrong choice of mode, not a limit of the closed form. For B3--B5 the two roots give the same profile.

\emph{Frozen modes.} The closed form agrees although the modes do not stay fixed in a deep crossing, where the distribution changes at order~$I_-/I_+$ (Sec.~\ref{sec:approx}). The reason is that the closed form does not use the final powers of the modes. Equation~\eqref{eq:budget} fixes the loss caused by each mode through lepton-number conservation, and the mode enters only through the shape~$B_K/(v-v')^2$.

\emph{Reactive limit.} The deep end states are not those of the reactive limit, which is close to the uniform rule of Ref.~\cite{Zaizen:2022cik}; that rule misses G5--G7 by an rms of about~$15\%$ and B3--B5 by about~$20$ to~$25\%$. For~$\gamma_K\gg|\Delta_K|$ at fixed~$\gamma_K$ the kernel of Eq.~\eqref{eq:golden} tends to~$y_KB_K/\gamma_K$, so the depletion follows~$B_K$ and is nearly uniform where~$|\Omega_K/K|$ is small. But the limit does not last: as the power saturates, the growth rate falls, and the late, narrow kernels restore the dependence on~$\Delta_K$. If the growth rate falls linearly with the power, the time-integrated kernel has the~$1/|\Delta_K|$ core of Eq.~\eqref{eq:arctan}. In the simulations the growth rate stays larger until late in the saturation, which weakens this core, but the kernel still depends on the~detuning.

So along these families depth does not by itself limit the closed form, but a narrow minority side does: for~$\gamma/|k|S\gtrsim1.5$--$2$ its neutrinos rotate together, as a beam does, and it stays partly overturned, as a minority beam can in four-beam simulations~\cite{Urquilla:2025idk}, even when it holds less than a tenth of the majority's lepton number (Secs.~\ref{sec:validity} and~\ref{sec:numerics}). Integrated quasi-linear theory fails there too, since it removes all the minority lepton number for any width. Beyond this we do not know what limits the closed form. For the strong instabilities, for example, it is closer to the simulation than quasi-linear theory in only~$4$ of the~$9$ simulations where we integrated~both.

\section{Relation to Earlier Work}\label{sec:old}

Our approach rests on perturbation theory for spins driven by waves, and it builds on several lines of earlier work. Duan and collaborators described collective flavor evolution as waves in space and time~\cite{Duan:2008fd,Duan:2021woc}. Izaguirre et al.\ derived the dispersion relation of fast modes~\cite{Izaguirre:2016gsx}, and Capozzi et al.\ brought in the plasma-physics classification of instabilities as absolute or convective~\cite{Capozzi:2017gqd}. Fiorillo and Raffelt have since built up a theory of fast flavor conversion on the model of plasma physics, and we use several of its results: the resonance of a mode with the neutrinos at its phase velocity~\cite{Fiorillo:2024bzm}, the action of one wave on the spins and the width~$\gamma/|k|$ of its resonance~\cite{Fiorillo:2026att}, the inverse-Landau growth rate of weak instabilities~\cite{Fiorillo:2024uki}, and quasi-linear theory~\cite{Fiorillo:2024qbl}, with which they computed the end state of simulations from one resonant mode at each velocity~\cite{Fiorillo:2026byh}. Johns contributed a thermodynamic picture of the end state and, with Kost, a transport theory of flavor waves~\cite{Johns:2023jjt,Johns:2025yxa}. We also use the theorem that growing modes exist if and only if the distribution has a crossing~\cite{Morinaga:2021vmc,Dasgupta:2021gfs,Dasgupta:2025quc}. To this we add three steps: the relaxation rate derived from single driven spins, with an average over a parcel that shows that at second order it does not depend on the phases of the waves, as in Ref.~\cite{Johns:2025yxa}, where only modes that share a~$K$ need the secular approximation; the conservation of lepton number by each mode separately, which the proof of global conservation in Ref.~\cite{Fiorillo:2026byh} shows term by term; and, from it, the end state in closed~form.

The depolarized end state itself was proposed in B20a and B20b. These papers found that fast conversion in a box depolarizes the minority side fully and the majority side by the amount that lepton-number conservation fixes. They traced the relaxation to the dephasing of the flavor vectors at different positions. In velocity, the cascade of power to small scales is a diffusion in the multipoles of the flavor field~\cite{Bhattacharyya:2020jpj}. The cascade in velocity also appears in Ref.~\cite{Johns:2020qsk}, and the one in wavenumber in the simulations of Ref.~\cite{Richers:2021nbx}. B22 turned the end state into a prescription for simulations~\cite{Bhattacharyya:2022eed}. For the randomization of the wave phases, which B20a observed and B22 assumed, the present paper gives a mechanism in two~steps. First, as we show for two beams, the pendulum breaks up, so that many band modes drive each neutrino at once (Sec.~\ref{sec:break}). Second, in the average over a parcel the drives of these modes add without cross terms, to second order in the waves and for any phases (Sec.~\ref{sec:golden}). Beyond second order we still assume random phases. In retrospect, the end state of B20b holds for shallow crossings that satisfy the window criterion, Eq.~\eqref{eq:window}, and the closed form, Eq.~\eqref{eq:closed}, replaces its expansion to linear order in~$v$.

We take this opportunity to point out an error in B22. Its estimate of the resting point agrees with simulations, but its derivation has a sign inconsistency between its Eqs.~(17a) and~(20). With the signs made consistent, the estimate has no real solution in the cases we checked, so it should not be~used.

All of this matters beyond simulations. The end state of fast conversion enters the physics of supernovae and neutron-star mergers, and much current work brings it into realistic models. Crossings are common in multidimensional supernova models~\cite{Abbar:2018shq}. Fast conversion has been included through parametric prescriptions in simulations of supernovae~\cite{Ehring:2023lcd,Ehring:2023abs} and of accretion disks after a merger~\cite{Li:2021vqj,Just:2022flt}, and through global quantum-kinetic transport in a merger~\cite{Nagakura:2023wbf}. Machine learning has been used to detect crossings in such models~\cite{Abbar:2023kta} and to predict the end state from the initial distribution~\cite{Abbar:2023ltx}. All of these need the end state as a function of the initial distribution. The closed form gives it from the distribution alone, with no free parameter, and it states where it should hold: for weak instabilities at shallow crossings that satisfy the window criterion, where it agrees with the relaxed simulations to a few percent. In that regime it could serve as a prescription in simulations and as a test of emulators trained on simulations.

\section{Summary}\label{sec:summary}

We have followed the fast instability from the pendulum to the end state, with each neutrino a spin driven by the unstable modes. The pendulum breaks because it spends most of its period waiting near the unstable state it grew from, and during the wait every band mode grows at its linear rate (Sec.~\ref{sec:break}). A sideband grows by~$\kappa\,e^{\gamma_{\rm sb}T}$ per period, Eq.~\eqref{eq:lam}, with a seed-independent return fraction~$\kappa$. For two beams the equations are integrable, and~$\kappa$ is exact for a small seed, Eq.~\eqref{eq:kappa}; it vanishes as~$q^2$, which sets the scale of the~breakup.

We believe that two beams in a periodic box dephase but do not strictly depolarize (Sec.~\ref{sec:twobeam}). In a continuum, the parcel average gives the quasi-linear rate of Eq.~\eqref{eq:golden} (Sec.~\ref{sec:golden}). We estimate that relaxation needs the resonances of the box modes to overlap and the detunings of the resonant neutrinos to be spread over more than the broadening of the drive; together these give the window criterion~$1/\NB\lesssim\gamma/|k|S\lesssim1$, Eq.~\eqref{eq:window} (Sec.~\ref{sec:validity}). Its upper limit is the condition for quasi-linear saturation rather than a pendulum~\cite{Fiorillo:2026att}.

We have tested the window criterion in~$156$ simulations of~$48$ distributions, all run and judged by the same rule (Sec.~\ref{sec:numerics}). No weakly unstable simulation relaxes well below the lower limit, just above it the onset depends on the shape of the distribution, and well within the criterion every weakly unstable simulation at a shallow crossing relaxes, on time average and up to~$t\gamma_{\max}=150$, the time we follow. The simulations test the need for many modes more than the lower limit itself. Near the upper limit the minority side moves coherently, and in long boxes it is left overturned by about~$20$ to~$40\%$.

The end state in closed form, Eq.~\eqref{eq:closed}, needs only~$G$, with no fitted parameter (Sec.~\ref{sec:profile}). Away from the crossing the majority side is only tilted by the saturated waves (Sec.~\ref{sec:endstate}). Tested on~$119$ relaxed simulations (Fig.~\ref{fig:p1}), the closed form misses the simulated profile~$p$ by about~$1\%$ (rms), at most~$6\%$, when the instability is weak and the crossing shallow. For deep crossings and strong instabilities, which our assumptions exclude, it is typically~$5$--$10\%$ off, and at most~$14\%$. In all relaxed simulations but three, whose minority side holds less than~$1\%$ of the lepton number, it puts~$1$--$15\%$ of the majority side's loss at the wrong velocities, much as integrated quasi-linear theory~does.

We have shown the breakup for two beams only; no simulation of ours shows a continuum pendulum that breaks up and then depolarizes. Beyond second order in the waves we assume random phases; randomizing the transverse phases at every point changes the evolution of driven four-beam simulations~\cite{Urquilla:2025idk}, a stronger operation than random wave phases. Near the upper limit of the window criterion the minority side can be left overturned, which neither prediction of the end state describes, and for strong instabilities the closed form is no closer to the simulations than quasi-linear theory.
\begin{acknowledgments}
I acknowledge the support of the Department of Atomic Energy, Govt.\ of India, under Project Identification Numbers RTI-4012 and RTI-4013.
\end{acknowledgments}

\section*{AI Use Disclosure}
I used Anthropic's Claude (Opus 5.5 and Fable 5.2) to digest the literature. I asked the questions and provided physical ideas and analytical arguments; they build on the literature and on my earlier work. Claude did algebra under my direction, and I checked it iteratively. Claude wrote and ran all the code. The one analytical result that Claude obtained without my intellectual input is the exact return fraction, Eq.~\eqref{eq:kappa}. After I guessed that the two-beam model is integrable, Claude found the integrable system in the mathematically demanding literature on nonlinear optics, digested it, adapted the proof to our equations and derived the formula, which I then checked. I drafted the text, and Claude helped me polish it extensively and keep it consistent across the~sections. I have checked the calculations, text, figures and code myself. I take responsibility for all of the~content.

\appendix

\section{Numerical Methods}\label{app:num}

All computations use Python with NumPy and SciPy. For Fig.~\ref{fig:sideband} we integrate the two-beam pendulum together with the~$6\times6$ linear equation~\eqref{eq:sideband} over one period, starting at a swing, with SciPy's \texttt{solve\_ivp} at relative tolerance~$10^{-10}$, for~$27$ values of~$q$ from~$0.05$ to~$2.6$, and remove the rotation of the transverse axes accumulated over the period. The eigenvalues of the resulting matrix, which takes a perturbation through one period, from NumPy's \texttt{linalg.eigvals}, give~$\lambda=\ln\rho/T$, with~$\rho$ the largest of their moduli. Tighter tolerances and a more precise period change~$\lambda$ by less than~$1\%$ inside the band, except at the smallest~$q$, where the relative error is~larger.

We integrate all simulations with a second-order (Strang) split-step method. Streaming is exact in Fourier space over half steps, with NumPy's \texttt{fft.rfft} and \texttt{fft.irfft}, and precession is an exact rotation, about the local field for two beams and about the midpoint field for the continuum. After each streaming step we rescale every~$\vP$ to its initial~length. The code for the simulations, the quasi-linear theory and the closed form, with the inputs of the simulations that the text names, is on GitHub~\href{https://github.com/basudasgupta/fast-flavor-depolarization-extended}{\faGithub} at \url{https://github.com/basudasgupta/fast-flavor-depolarization-extended}.

The two-beam simulations of Fig.~\ref{fig:boxtest} and Sec.~\ref{sec:dephasing} have~$\Delta x=0.05$, and we vary~$\Delta t$ from~$0.02$ to~$0.0025$; the simulation of Fig.~\ref{fig:boxtest}, with~$L=8$, has~$160$ grid points and~$\Delta t=0.005$. Their early evolution is converged, and their late state depends on the time step. In Fig.~\ref{fig:boxtest} the main mode has the period of the~pendulum. In boxes with~$3$ to~$45$ band modes the minority beam first falls to half its initial value at the same time for every time step and for a fourth-order composition of the splitting. We take~$\Delta t\ne\Delta x$. With~$\Delta t=\Delta x$ the two beams, which move in opposite directions, meet only on sites of equal parity, so the lattice splits into two sublattices that are not coupled, and box averages mix two independent copies of the~system.

The continuum simulations of Sec.~\ref{sec:numerics} have a grid spacing~$\Delta x\le0.5$ (up to~$2$ for the slowest instabilities) and a time step~$\Delta t\,\gamma_{\max}=0.002$--$0.015$.
Velocity bins of spacing~$\Delta v$ come back into phase after the recurrence time~$2\pi/(|k|\Delta v)$. We use~$256$ to~$2816$ bins, so that this time exceeds~$150/\gamma_{\max}$ for~$|k|=|k|_{90}$, the 90th percentile of~$|k|$ over the band; in every simulation of the set it comes after~$t\gamma_{\max}=150$. The seed is noise of relative amplitude~$10^{-6}$. Of the~$156$ simulations, $66$ have one realization of it, $74$ have two and~$16$ have three. Up to~$t\gamma_{\max}=150$ lepton number is conserved to~$1\%$ of~$I_-$ in every~simulation. For~$\NB$, Eq.~\eqref{eq:NB}, we take~$|\band|$ as the total length of the intervals of~$K$ with~$\gamma>0.05\,\gamma_{\max}$.

The two simulations of Fig.~\ref{fig:relax} have~$1024\times384$ and~$1200\times640$ points in~$x$ and~$v$ and~$\Delta t=0.1$. They run to~$t\gamma_{\max}=150$, before the recurrence times of their velocity grids, $t\approx1830$ and~$4260$, and lepton number is conserved to better than~$10^{-3}$ of~$I_-$. The~$a=0.05$ simulation has three realizations of the seed noise and the~$a=0.01$ simulation two. Figure~\ref{fig:closed} shows a separate simulation of the~$a=0.05$ distribution, with the first realization of the seed noise on~$1024\times128$ points, averaged over~$250<t<400$, i.e., $38<t\gamma_{\max}<61$, before the recurrence time of that grid, $t\approx610$; it conserves lepton number to~$2\times10^{-4}$ of~$I_-$.

The end state of the~$a=0.05$ simulation is converged in resolution, and the seed limits its accuracy. For this test every simulation starts from the same realization of the seed noise, drawn on a fixed grid of~$512\times128$ points, and we average~$p$ over~$250<t<550$. Measured by the rms change of~$p$ on the majority side, doubling the spatial grid twice ($512$, $1024$, $2048$ points) or the velocity grid twice ($128$, $256$, $512$ bins), or halving the time step twice ($0.2$, $0.1$, $0.05$), changes the profile by at most about~$3\times10^{-4}$ and the minority residual by less than~$10^{-3}$, and the last two refinements converge at the second order of the scheme. Three realizations of the seed noise, by contrast, differ by~$2\times10^{-3}$ in the profile and leave a minority residual of about~$-4$ to~$-5\%$. Unlike the two-beam simulations, this simulation, with~$L=400$ ($59$ band modes), thus reaches an end state that does not depend on the time step (Sec.~\ref{sec:dephasing}). For three more simulations of the set we repeated one realization with twice the velocity bins and half the time step, or with half the time step alone, and their residuals change by about~$0.02$ at~most.

The end state of a simulation is known to about the spread between noise realizations, so~$f$ of Eq.~\eqref{eq:f} is known to a few percent. Two realizations of one simulation typically differ in~$p$ by about~$1\%$ (rms), as much as the closed form typically misses the simulation, and the profile typically changes by less than~$1\%$ between~$100<t\gamma_{\max}<125$ and~$125<t\gamma_{\max}<150$. In~$9$ of the relaxed simulations the residual still oscillates about its average by more than~$15\%$ (rms). Three of them satisfy the window criterion well, at~$\gamma/|k|S=1.2$ with~$5$ to~$10$ band modes. Thirty-two relaxed simulations run on to~$t\gamma_{\max}=300$. Between~$125$--$150$ and~$275$--$300$ their profiles typically change by a few percent, the median rms deviation of the closed form from them rises from about~$5\%$ to about~$6\%$, and one verdict changes, that of the cubic distribution with~$d=0.4$, whose residual, near~$15\%$ in magnitude, crosses the~threshold.

We integrate the quasi-linear equations for~$62$ of the relaxed simulations, from the seed of the simulation and for as long as it runs, on~$128$ to~$512$ velocity bins and on the modes of the box with~$\gamma>0.02\,\gamma_{\max}$, and we solve the dispersion relation at every step. We use an integration only if it conserves lepton number to~$1\%$ of~$I_-$. For the quasi-linear curve of Fig.~\ref{fig:closed} we integrate on the modes and velocity bins of that simulation, from the seed power, follow the frequency of each mode by Newton's method on the dispersion relation, and switch a mode off once its growth rate falls below~$2\times10^{-4}$. We evaluate Eqs.~\eqref{eq:kres} and~\eqref{eq:closed} on the velocity bins by the midpoint rule, and find the factor~$c$ of~$p=e^{-c\Phi}$ with SciPy's \texttt{brentq}.

\section{The Distributions}\label{app:dists}

Tables~\ref{tab:dists} and~\ref{tab:dists2} list the~$48$ distributions simulated in Sec.~\ref{sec:numerics}, and, for the~$14$ distributions of the simulations that the text discusses, the names of those~simulations.

\begin{table*}[t]
\caption{The~$21$ Gaussian distributions simulated in Sec.~\ref{sec:numerics}, in two groups, each headed by its formula. Top: parameters~$(s,a,\sigma)$; $\sigma=\infty$ is a flat minority side, and~$(0.5,a,\infty)$ with~$a=0.01$ and~$0.05$ are the distributions of Figs.~\ref{fig:relax} and~\ref{fig:closed}. Bottom: $g_\sigma$ is normalized to unit integral on~$[-1,1]$, and the parameters are~$(\alpha,\sigma_\nu,\sigma_{\bar\nu})$; since~$\alpha>1$, $G$ is taken with the opposite overall sign, so that~$\int\dd v\,G>0$. Columns: name of the simulation with this distribution, for the simulations the text discusses; parameters; maximal growth rate~$\gamma_{\max}$; $\gamma/|k|$ of the fastest mode; $S$, the range of resonant velocities of the modes with~$\gamma>\gamma_{\max}/2$; $\gamma/|k|S$; minority-to-majority lepton number~$I_-/I_+$; number of simulations of this distribution in Fig.~\ref{fig:window}, and their box lengths~$L$ (their range, if more than two).}
\label{tab:dists}
\begin{tabular*}{\textwidth}{@{}l@{\extracolsep{\fill}}lrrrrrrr@{}}
\toprule
 & parameters & $\gamma_{\max}$ & $\gamma/|k|$ & $S$ & $\gamma/|k|S$ & $I_-/I_+$ & sims. & $L$ \\
\midrule
\multicolumn{9}{c}{$G=e^{-(1-v)^2/2s^2}-a\,e^{-(1+v)^2/2\sigma^2}$}\\[2pt]
 & $(s,a,\sigma)$ & & & & & & & \\
 & 0.3, 0.0003, $\infty$ & 0.0057 & 0.05 & 0.54 & 0.09 & 0.00058 & 1 & 614 \\
G1 & 0.3, 0.001, $\infty$ & 0.0147 & 0.13 & 0.62 & 0.21 & 0.0022 & 4 & 47--278 \\
G4 & 0.3, 0.0655, $\infty$ & 0.1976 & 2.28 & 1.91 & 1.20 & 0.24 & 8 & 21--236 \\
 & 0.3, 0.1, 0.02 & 0.0479 & 0.45 & 0.28 & 1.62 & 0.0067 & 2 & 127, 255 \\
 & 0.4, 0.13, $\infty$ & 0.2843 & 2.30 & 1.86 & 1.23 & 0.36 & 1 & 176 \\
 & 0.5, 0.01, $\infty$ & 0.0461 & 0.15 & 0.37 & 0.40 & 0.0055 & 6 & 18--600 \\
 & 0.5, 0.05, $\infty$ & 0.1521 & 0.59 & 0.66 & 0.89 & 0.054 & 1 & 400 \\
 & 0.5, 0.2291, $\infty$ & 0.3616 & 2.36 & 1.60 & 1.48 & 0.55 & 8 & 12--142 \\
 & 0.5, 0.0616, 0.05 & 0.0598 & 0.19 & 0.16 & 1.20 & 0.0060 & 6 & 18--240 \\
G3 & 0.5, 0.6, 0.05 & 0.2044 & 0.71 & 0.32 & 2.23 & 0.060 & 3 & 18--63 \\
 & 0.7, 0.3, 0.02 & 0.0659 & 0.10 & 0.063 & 1.62 & 0.0075 & 2 & 48, 113 \\
 & 0.7, 0.1, 0.1 & 0.0746 & 0.12 & 0.13 & 0.87 & 0.0085 & 1 & 159 \\
 & 0.7, 0.2, 0.1 & 0.1267 & 0.21 & 0.18 & 1.17 & 0.022 & 1 & 106 \\
 & 0.7, 0.3, 0.1 & 0.1674 & 0.28 & 0.20 & 1.37 & 0.035 & 1 & 86 \\
 & 0.7, 0.45, 0.1 & 0.2186 & 0.38 & 0.23 & 1.64 & 0.056 & 1 & 70 \\
G2 & 0.7, 0.6, 0.1 & 0.2630 & 0.47 & 0.26 & 1.85 & 0.078 & 9 & 6.0--197 \\
\addlinespace[3pt]
\multicolumn{9}{c}{$G=g_{\sigma_\nu}(v)-\alpha\,g_{\sigma_{\bar\nu}}(v),\quad g_\sigma\propto e^{-(v-1)^2/2\sigma^2}$}\\[2pt]
 & $(\alpha,\sigma_\nu,\sigma_{\bar\nu})$ & & & & & & & \\
 & 1.270, 0.240, 0.203 & 0.0531 & 0.28 & 1.61 & 0.17 & 0.12 & 1 & 300 \\
 & 1.184, 0.240, 0.203 & 0.0504 & 0.32 & 1.98 & 0.16 & 0.2 & 1 & 300 \\
G5 & 1.126, 0.240, 0.203 & 0.0473 & 0.34 & 1.55 & 0.22 & 0.3 & 1 & 300 \\
G6 & 1.077, 0.240, 0.203 & 0.0435 & 0.32 & 1.92 & 0.17 & 0.45 & 1 & 300 \\
G7 & 1.046, 0.240, 0.203 & 0.0405 & 0.29 & 1.91 & 0.15 & 0.6 & 1 & 300 \\
\bottomrule
\end{tabular*}
\end{table*}

\begin{table*}[t]
\caption{The box-shaped, piecewise-linear and cubic distributions; columns as in Table~\ref{tab:dists}. Each group is headed by its formula; the cubic distributions have their crossing at~$v_c=0$. In all three~$d=I_-/I_+$, and~$v_c=0$ gives the distributions of B20b and B22.}
\label{tab:dists2}
\begin{tabular*}{\textwidth}{@{}l@{\extracolsep{\fill}}lrrrrrrr@{}}
\toprule
 & parameters & $\gamma_{\max}$ & $\gamma/|k|$ & $S$ & $\gamma/|k|S$ & $I_-/I_+$ & sims. & $L$ \\
\midrule
\multicolumn{9}{c}{$G=\begin{cases}1, & v>v_c,\\ -d\,\dfrac{1-v_c}{1+v_c}, & v<v_c\end{cases}$}\\[4pt]
 & box-shaped, $(d,v_c)$ & & & & & & & \\
B1 & 0.01, $0.25$ & 0.0518 & 0.15 & 0.66 & 0.23 & 0.01 & 6 & 7.7--293 \\
 & 0.03, $0.125$ & 0.1223 & 0.26 & 0.73 & 0.36 & 0.03 & 6 & 6.5--240 \\
 & 0.05, $0$ & 0.1864 & 0.30 & 0.71 & 0.42 & 0.05 & 8 & 5.0--105 \\
B2 & 0.1, $0$ & 0.2897 & 0.46 & 0.77 & 0.61 & 0.1 & 14 & 4.0--91 \\
 & 0.19, $-0.625$ & 0.5531 & 0.36 & 0.34 & 1.07 & 0.19 & 6 & 3.0--30 \\
B3 & 0.2, $-0.5$ & 0.5606 & 0.43 & 0.45 & 0.94 & 0.2 & 1 & 26 \\
 & 0.2, $0$ & 0.4391 & 0.74 & 0.86 & 0.86 & 0.2 & 8 & 3.0--68 \\
B4 & 0.3, $-0.5$ & 0.7233 & 0.60 & 0.47 & 1.28 & 0.3 & 1 & 23 \\
B5 & 0.45, $-0.5$ & 0.9368 & 0.90 & 1.89 & 0.48 & 0.45 & 1 & 20 \\
 & 0.45, $0$ & 0.6990 & 1.25 & 1.91 & 0.65 & 0.45 & 1 & 29 \\
 & 0.6, $-0.5$ & 1.1281 & 1.27 & 1.81 & 0.70 & 0.6 & 1 & 16 \\
 & 0.6, $0.25$ & 0.6241 & 1.81 & 1.45 & 1.24 & 0.6 & 1 & 32 \\
\addlinespace[3pt]
\multicolumn{9}{c}{$G=\begin{cases}2(v-v_c), & v>v_c,\\ 2d\Big(\dfrac{1-v_c}{1+v_c}\Big)^2(v-v_c), & v<v_c\end{cases}$}\\[4pt]
 & piecewise-linear, $(d,v_c)$ & & & & & & & \\
 & 0.01, $-0.25$ & 0.1550 & 0.19 & 0.43 & 0.43 & 0.01 & 5 & 7.2--104 \\
 & 0.025, $0$ & 0.1828 & 0.43 & 0.62 & 0.70 & 0.025 & 6 & 11--153 \\
 & 0.03, $-0.75$ & 0.5162 & 0.22 & 0.22 & 1.00 & 0.03 & 2 & 1.7, 6.8 \\
 & 0.05, $0$ & 0.2716 & 0.64 & 0.68 & 0.94 & 0.05 & 6 & 11--179 \\
L1 & 0.1, $-0.75$ & 1.0219 & 0.48 & 0.27 & 1.77 & 0.1 & 6 & 1.7--22 \\
 & 0.1, $0$ & 0.4004 & 0.98 & 0.75 & 1.31 & 0.1 & 8 & 10--111 \\
 & 0.2, $0$ & 0.5888 & 1.54 & 1.98 & 0.78 & 0.2 & 1 & 87 \\
 & 0.4, $0$ & 0.8589 & 2.29 & 1.95 & 1.18 & 0.4 & 1 & 66 \\
 & 0.6, $0$ & 1.0633 & 2.69 & 1.82 & 1.47 & 0.6 & 1 & 56 \\
\addlinespace[3pt]
\multicolumn{9}{c}{$G=\begin{cases}4v^3, & v>0,\\ 4d\,v^3, & v<0\end{cases}$}\\[4pt]
 & cubic, $d$ & & & & & & & \\
 & 0.012 & 0.1574 & 0.62 & 0.56 & 1.11 & 0.012 & 1 & 329 \\
 & 0.025 & 0.2332 & 0.92 & 0.62 & 1.47 & 0.025 & 1 & 263 \\
 & 0.05 & 0.3388 & 1.39 & 1.97 & 0.71 & 0.05 & 1 & 206 \\
C1 & 0.1 & 0.4928 & 2.16 & 1.97 & 1.10 & 0.1 & 1 & 157 \\
 & 0.2 & 0.7126 & 3.28 & 1.94 & 1.69 & 0.2 & 1 & 113 \\
 & 0.4 & 1.0209 & 4.30 & 1.93 & 2.23 & 0.4 & 1 & 83 \\
\bottomrule
\end{tabular*}
\end{table*}

\bibliographystyle{JHEP}
\bibliography{refs}

\end{document}